\documentclass[aps,prl,reprint,superscriptaddress,amsmath,amssymb,floatfix,longbibliography]{revtex4-2}
\usepackage[T1]{fontenc}
\usepackage{lmodern}
\usepackage{graphicx,bm,physics}
\usepackage[colorlinks=true,linkcolor=blue,citecolor=blue,urlcolor=blue]{hyperref}
\usepackage{orcidlink}
\graphicspath{{figures/}}

\begin{document}
\title{Optimal Control of Spin Qubit Shuttling in Silicon Devices}
\author{Xiao-Yu Dong\,\orcidlink{0009-0006-4937-3539}}
\affiliation{State Key Laboratory of Semiconductor Physics and Chip Technologies, Institute of Semiconductors, Chinese Academy of Sciences, Beijing 100083, China}
\affiliation{Center of Materials Science and Opto-Electronic Technology, University of Chinese Academy of Sciences, Beijing 100049, China}

\author{Jun-Wei Luo\,\orcidlink{0000-0002-1147-8267}}
\email{jwluo@semi.ac.cn}
\affiliation{State Key Laboratory of Semiconductor Physics and Chip Technologies, Institute of Semiconductors, Chinese Academy of Sciences, Beijing 100083, China}
\affiliation{Center of Materials Science and Opto-Electronic Technology, University of Chinese Academy of Sciences, Beijing 100049, China}

\author{Wen-Long Ma\,\orcidlink{0000-0002-5080-407X}}
\email{wenlongma@semi.ac.cn}
\affiliation{State Key Laboratory of Semiconductor Physics and Chip Technologies, Institute of Semiconductors, Chinese Academy of Sciences, Beijing 100083, China}
\affiliation{Center of Materials Science and Opto-Electronic Technology, University of Chinese Academy of Sciences, Beijing 100049, China}
\date{December 3, 2026}
\begin{abstract}
Scalable silicon quantum processors require coherent connections between spatially separated
qubits, and spin qubit shuttling offers a promising means of transmitting quantum information.
However, current shuttling schemes based on adiabatic control are often limited by nonadiabatic excitations and spin decoherence during shuttling, so an approach that combines local adiabatic control with optimization of the final spin fidelity is highly desirable. Here we develop a framework for optimal control of spin qubit shuttling in silicon devices. The framework incorporates bucket-brigade and conveyor-mode shuttling within a common description of coupled orbital--valley--spin dynamics affected by noise and dissipation. We derive local adiabatic reference waveforms from the nonadiabatic susceptibility and refine them by optimizing the terminal spin-transfer fidelity. For both shuttling models in practical silicon devices, the optimized protocols achieve average transfer infidelities below $10^{-4}$. Our results provide a systematic approach to high-fidelity spin qubit shuttling for scalable silicon quantum processors.
\end{abstract}
\maketitle

\textit{Introduction---}Scalable quantum computing with silicon spin-qubit processors requires coherent connections between spatially separated qubits~\cite{Loss1998,Zwanenburg2013,Yoneda2018,
Noiri2022Gates,Xue2022,Philips2022,Skinner2003,Taylor2005,
Vandersypen2017,Veldhorst2017,Li2018,Kunne2024}.
Such connections can be established by spin-qubit shuttling, in which spin qubits carrying quantum information are physically transported~\cite{Baart2016,Mills2019,Seidler2022,
Zwerver2023,Xue2024QuBus}.
Early experiments demonstrated on-demand single-electron transfer between distant quantum dots using surface acoustic waves~\cite{Hermelin2011,McNeil2011}, followed by the transfer of spin qubits carried by individual electrons~\cite{Bertrand2016}.
Shuttling is typically implemented either by bucket-brigade transfer between neighboring quantum dots or by conveyor-mode transport in a moving potential well~\cite{Langrock2023}.
Recent experiments have realized coherent spin transport~\cite{Fujita2017,Flentje2017,Yoneda2021,
Mortemousque2021,DeSmet2025,vanRiggelenDoelman2024},
spatial separation of entangled spins~\cite{Jadot2021,Struck2024}, and shuttling-assisted two-qubit gates~\cite{Noiri2022Shuttle,Matsumoto2026}.

High-fidelity shuttling requires both reliable charge transfer and preservation of the encoded spin
state~\cite{Hanson2007}. Early proposals employed coherent tunneling by adiabatic
passage between spatially separated quantum dots~\cite{Greentree2004}.
Subsequent studies developed optimal transfer pulses
for quantum-dot and donor chains~\cite{Zhang2013},
including robust controls against parameter
uncertainties~\cite{Zhang2014Robust}. However, nonadiabatic excitations and spin decoherence can degrade the transfer
fidelity~\cite{Burkard2023}.
Spatial disorder and temporal noise also influence the coupled orbital, valley, and spin dynamics during electron shuttling in silicon~\cite{Friesen2007,Culcer2010,
Gamble2013,PaqueletWuetz2022,Connors2019,Ginzel2020}.
Shuttling-based measurements have resolved the spatial variation of valley splitting and its impact on spin coherence, providing experimental input for control
design~\cite{Volmer2024,Volmer2026}. 
Local adiabatic schedules suppress nonadiabatic excitation
by slowing the passage through avoided crossings~\cite{Zener1932,
Roland2002,MartinezGaraot2015,Buonacorsi2020}.
Control optimization has also been extended to conveyor-mode transport in the presence of charged defects,
where tailored gate pulses suppress orbital excitation~\cite{Ermoneit2023}.
Current approaches also employ spatially varying velocity profiles to suppress excitation along transport paths with nonuniform valley splitting~\cite{Losert2024,Oda2026}.
Adiabatic reference controls have also served as initial
conditions for numerical optimization of finite-time quantum
state preparation~\cite{Caneva2009,Brif2014}.
However, the final spin fidelity also depends on coherent interference, relaxation, and dephasing, and thus requires control beyond local adiabaticity~\cite{Krzywda2020,Krzywda2021,Petit2018,Huang2013,
Feng2023,Volmer2026,Ginzel2020}.
Therefore, it is highly desirable to develop a systematic approach that combines local adiabatic control with optimization of the final spin fidelity.

In this Letter, we present a framework for optimal spin-qubit shuttling in silicon devices based on the Pontryagin maximum principle (PMP). 
We describe bucket-brigade and conveyor-mode transport
using a common orbital--valley--spin model and derive
effective models that reduce to a local Landau--Zener
Hamiltonian near isolated avoided crossings.
This common description relates the local nonadiabatic
susceptibility to the transport schedule, guiding the
construction of local adiabatic (LA) protocols for a
fixed transport duration.
Further optimization using PMP suppresses leakage and
reduces the six-state mean infidelity below $10^{-4}$
in both modeled devices under noise and dissipation,
averaged over the noise ensemble used for optimization.
We further assess robustness to independent temporal
noise realizations while keeping the control waveforms
and calibrated phase fixed.

\begin{figure}[!b]
    \centering
    \includegraphics[width=0.48\textwidth]{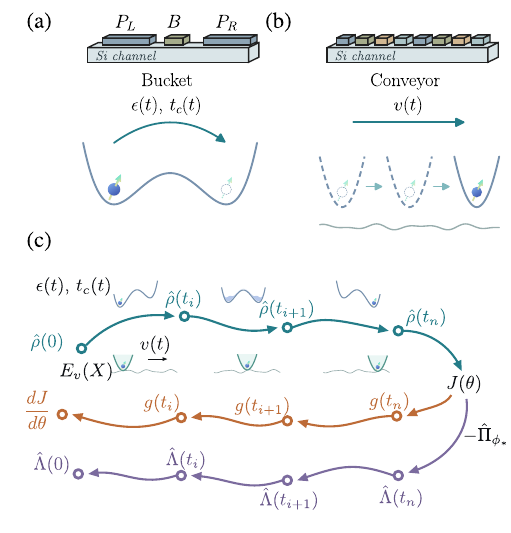}
    \caption{Silicon devices and optimal-control framework for
    spin-qubit shuttling.
    (a) Interdot transfer controlled by detuning $\epsilon(t)$
    and tunnel coupling $t_c(t)$.
    $P_L$ and $P_R$ denote the left and right plunger gates,
    and $B$ the interdot barrier gate.
    (b) Conveyor transport at velocity $v(t)$ through
    spatially varying valley splitting $E_v(X)$.
    Blue spheres and arrows represent electrons and spins;
    dashed outlines indicate other transport stages.
    (c) Forward propagation of $\hat\rho(t)$ (teal) gives
    $J(\theta)$.
    Backward propagation of $\hat\Lambda(t)$ (purple)
    from $-\hat\Pi_{\phi_*}$ accumulates gradient
    contributions $g(t)$ (orange) for control updates
    at fixed path and duration.
    Potential profiles are schematic.}
    \label{Fig1:framework}
\end{figure}

\textit{General shuttling model---}We consider electron-spin shuttling in gate-defined silicon
quantum dots. The effective-mass Hamiltonian for motion along the
transport direction $x$ reads
\begin{equation}
\hat H_\ell(t)
=\frac{\hat p^2}{2m_t}+U(\hat x,t)
+\hat H_v+\hat H_Z+\hat H_m,
\label{eq:lab-hamiltonian}
\end{equation}
where $m_t$ is the transverse effective mass in silicon
and $U(x,t)$ is the gate-controlled confinement potential.
The terms $\hat H_v$, $\hat H_Z$, and $\hat H_m$
describe valley coupling, Zeeman splitting, and spin mixing,
respectively.
Bucket-brigade shuttling is realized through controlled
tunneling between neighboring dots by tuning the interdot
detuning and tunnel barrier [Fig.~\ref{Fig1:framework}(a)],
while conveyor-mode shuttling transports the electron
in a continuously moving potential well
[Fig.~\ref{Fig1:framework}(b)].

In the fixed crystal-valley basis, the local valley Hamiltonian
reads $\hat v(\Delta)=\Re\Delta\,\hat\nu_x-\Im\Delta\,\hat\nu_y$.
The magnitude of $\Delta$ sets the valley splitting
$E_v=2|\Delta|$, while its phase determines the local
valley eigenstates.
Valley-dependent Zeeman splitting is included through
$[E_Z/2+\delta_{vZ}\hat n(\Delta)]\hat\sigma_z$,
where $\hat n(\Delta)=\hat v(\Delta)/|\Delta|$,
$E_Z$ is the valley-independent contribution, and
$\delta_{vZ}$ parametrizes the valley-dependent shift.
We model spin mixing as
$\hat H_m=\hat A_{\rm so}\hat\sigma_x
+\lambda_{\rm sv}\hat\nu_z\hat\sigma_x$,
with $\hat A_{\rm so}$ a Hermitian orbital operator
describing spin--orbit mixing and $\lambda_{\rm sv}$
the spin--valley coupling strength.
Here, $\hat\nu_i$ and $\hat\sigma_i$ are Pauli operators
acting on the valley and spin subspaces, respectively;
identity factors are implicit.

To describe both shuttling modes within a common framework,
we project the local couplings onto the retained orbital
states and perturbatively eliminate energetically remote
states near an isolated avoided crossing, obtaining
\begin{equation}
\hat H_{\rm eff}(q)
=c(q)\mathbb I+\frac12\bm h(q)\cdot\hat{\bm\eta},
\label{eq:general-effective-model}
\end{equation}
where $c(q)$ is a common energy shift and $\hat\eta_i$
are Pauli operators in the retained two-level subspace.
The magnitude of $\bm h(q)$ sets the energy gap,
while its direction determines the eigenstates.
Linearization near a nonzero gap minimum gives
the local Landau--Zener form in a fixed rotated basis.
The path coordinate $q$ denotes interdot detuning
for bucket-brigade shuttling or well position
for conveyor-mode shuttling.

\textit{Bucket-brigade and conveyor-mode shuttling---}Bucket-brigade transfer proceeds through a charge anticrossing
opened by interdot tunneling.
The bare orbital Hamiltonian reads
$\epsilon(t)\hat\tau_z/2+t_c(t)\hat\tau_x$,
with detuning $\epsilon$, tunnel coupling $t_c$,
and Pauli operators $\hat\tau_i$ in the localized left-right basis.
For an isolated charge anticrossing, we apply a
Schrieffer--Wolff transformation to eliminate excited valley
and off-resonant spin states, obtaining the effective
detuning $\tilde\epsilon$ and tunnel amplitude $\tilde t$.
Near the gap minimum at $\epsilon_b$, a first-order
expansion along the gate path gives, in a fixed rotated basis,
the local Landau--Zener form
\begin{equation}
\hat H_b(t)
\simeq
\frac{\kappa_b[\epsilon(t)-\epsilon_b]}{2}\hat\eta_z
+\frac{g_b}{2}\hat\eta_x.
\label{eq:bucket-orbital}
\end{equation}
Here, $\bm h_b=(2\Re\tilde t,-2\Im\tilde t,\tilde\epsilon)$
determines the minimum gap $g_b=|\bm h_b(\epsilon_b)|>0$
and local slope $\kappa_b=|d\bm h_b/d\epsilon|_{\epsilon_b}$,
with the derivative taken along the gate path.

In conveyor-mode shuttling, the moving quantum dot samples
spatial variations in valley coupling.
We use a harmonic potential
$U(x,t)=m_t\omega_o^2[x-X(t)]^2/2$,
with center $X(t)$ and orbital spacing $E_o=\hbar\omega_o$.
The retained orbitals share a complex valley coupling $\Delta(X)$,
and the moving basis contributes $-\dot X\hat p$.
We also apply a Schrieffer--Wolff transformation,
eliminating excited orbitals and off-resonant spin states
to obtain the corrected valley vector
$\tilde{\bm h}_c=(2\Re\Delta,-2\Im\Delta,0)+\delta\bm h_c$.
The correction $\delta\bm h_c$ accounts for valley-dependent
Zeeman shifts, spin mixing, and virtual orbital transitions.
Near a nonzero minimum of the corrected gap at $X_c$,
a first-order expansion and a fixed basis rotation give
\begin{equation}
\hat H_c(t)
\simeq
\frac{\alpha_c[X(t)-X_c]}{2}\hat\eta_z
+\frac{g_c}{2}\hat\eta_x,
\label{eq:conveyor-lz}
\end{equation}
where $g_c=|\tilde{\bm h}_c(X_c)|$ and
$\alpha_c=|\partial_X\tilde{\bm h}_c(X_c)|$.
The velocity sets the effective sweep rate
$\alpha_c\dot X(t)$, with adiabatic following requiring
$\hbar\alpha_c|\dot X(t)|\ll g_c^2$ near the crossing.
For negligible coupling corrections, we recover
$g_c=2|\Delta(X_c)|$ and
$\alpha_c=2|\partial_X\Delta(X_c)|$.

The local models relate nonadiabatic excitation to the
energy gaps and eigenstate variations along the path,
providing the basis for analytic adiabatic controls.
The main results of the effective-model reduction are
summarized in the End Matter.
Further details are given in Sec.~I of the
Supplemental Material (SM)~\cite{SupplementalMaterial}.

\textit{Optimal shuttling control---}We seek control waveforms that maximize electron-spin
transfer fidelity at a fixed duration
$T$~\cite{Koch2022,Glaser2026}.
For each shuttling mode, we prescribe a gate path
parameterized by $s\in[0,1]$ and control its traversal
through $w_\theta(s)=dt/ds>0$, with
$\int_0^1w_\theta(s)\,ds=T$.
With a finite-basis parameterization~\cite{Doria2011,Caneva2011},
the parameters $\theta=(\theta_1,\ldots,\theta_M)$
shape the detuning and tunnel-coupling pulses
$\epsilon(t)=\epsilon[s(t)]$ and $t_c(t)=t_c[s(t)]$
for bucket-brigade shuttling and the well velocity
$v(t)=X'[s(t)]/w_\theta[s(t)]$
for conveyor-mode shuttling.

We encode the spin qubit in
$\ket{g_e(s)}\otimes\ket{\uparrow,\downarrow}$,
where $\ket{g_e(s)}$ is the ground state of the electronic
Hamiltonian $\hat H_e(s)=\operatorname{Tr}_\sigma\hat H_0(s)/2$.
Our objective is to transfer this qubit to the final
orbital--valley ground state while preserving its spin state
up to a common $z$ rotation.
For each of the six spin Pauli eigenstates $\ket{\psi_r}$,
we initialize the system in
$\ket{g_e(0)}\otimes\ket{\psi_r}$ and minimize
\begin{equation}
J(\theta)
=1-\max_\phi
\mathbb E\!\left[
\operatorname{Tr}\!\left(
\hat\Pi_\phi\hat\rho(1)
\right)
\right],
\label{eq:fidelity}
\end{equation}
where $\mathbb E$ averages over the six inputs and noise
realizations with weights $p_\xi/6$, $\sum_\xi p_\xi=1$.
Input and noise indices are implicit.
The projector $\hat\Pi_\phi$ selects the target state
$\ket{g_e(1)}\otimes\hat R_z(\phi)\ket{\psi_r}$,
with $\hat R_z(\phi)=e^{-i\phi\hat\sigma_z/2}$.
The common phase $\phi$ accounts for the accumulated
spin precession, so that $J$ captures both leakage
from the target orbital--valley state and residual
spin errors.

To compute the parameter gradients, we use the adjoint-state
formulation of PMP~\cite{Pontryagin1962,Boscain2021,Ansel2024}.
For each input and classical noise realization, the density matrix
in the eight-dimensional orbital--valley--spin space
obeys~\cite{Koch2016,Teske2022}
\begin{equation}
\frac{d\hat\rho}{ds}
=\mathcal L\hat\rho
=-\frac{i}{\hbar}[\hat H,\hat\rho]
+\sum_k\mathcal D[\hat L_k]\hat\rho,
\label{eq:master-main}
\end{equation}
where $\hat H=w(\hat H_0+\hat H_n)+\hat G$ is the
path-coordinate Hamiltonian,
$\hat L_k=\sqrt{w}\,\hat C_k$, and $w=w_\theta(s)$.
Here, $\hat H_n$ describes classical noise, $\hat G$
accounts for the moving orbital basis, and $\hat C_k$
are physical-time jump operators entering the dissipator
$\mathcal D[\hat L]\hat\rho
=\hat L\hat\rho\hat L^\dagger
-\{\hat L^\dagger\hat L,\hat\rho\}/2$.
Forward integration gives the density matrices, cost,
and fidelity-maximizing phase $\phi_*$.
The adjoint state satisfies
\begin{equation}
\frac{d\hat\Lambda}{ds}
=-\mathcal L^\dagger\hat\Lambda
=-\frac{i}{\hbar}[\hat H,\hat\Lambda]
-\sum_k\mathcal D^\dagger[\hat L_k]\hat\Lambda,
\label{eq:costates-main}
\end{equation}
where
$\mathcal D^\dagger[\hat L]\hat\Lambda
=\hat L^\dagger\hat\Lambda\hat L
-\{\hat L^\dagger\hat L,\hat\Lambda\}/2$.
Backward integration from
$\hat\Lambda(1)=-\hat\Pi_{\phi_*}$ yields
\begin{equation}
\frac{dJ}{d\theta_m}
=-\int_1^0
\mathbb E\!\left[
\operatorname{Tr}\!\left(
\hat\Lambda^\dagger
\frac{\partial\mathcal L}{\partial\theta_m}
\hat\rho
\right)
\right]ds.
\label{eq:pmp}
\end{equation}
With fixed input and target definitions, the gradient
is evaluated at fixed $\phi_*$ by stationarity in $\phi$,
wherever the phase-optimized cost is differentiable.

Figure~\ref{Fig1:framework}(c) illustrates the forward
and backward passes, with the gradient integral
accumulated during backward
propagation~\cite{Khaneja2005,Machnes2011}.
At fixed $\hat\rho$ and $\hat\Lambda$, the integrand
can be expressed as a vector--Jacobian product,
\begin{equation}
\operatorname{Tr}\!\left[
\hat\Lambda^\dagger
(\partial_{\theta_m}\mathcal L)\hat\rho
\right]
=
-\operatorname{Tr}\!\left[
\left(
\partial_{\theta_m}\frac{d\hat\Lambda}{ds}
\right)^\dagger\hat\rho
\right].
\label{eq:control-gradient}
\end{equation}
For time-dependent noise, the gradient accounts for
both $w_\theta(s)$ and
$t_\theta(s)=\int_0^s w_\theta(u)\,du$,
since the transport rate determines when fluctuations
are sampled.
We obtain the PMP controls from numerical LA using
discrete-adjoint gradients and a constrained trust-region
method.
Further details are given in Sec.~II of the
SM~\cite{SupplementalMaterial}.

\textit{Local adiabatic control---}We use local adiabatic control to slow transport near avoided crossings, providing a reference for PMP optimization.
To derive analytic waveforms, we consider an isolated avoided crossing,
$\hat H_2(q)=c(q)\mathbb I+
[g\hat\eta_x+\kappa(q-q_*)\hat\eta_z]/2$,
in a fixed basis.
Here, $q$ denotes detuning or position, and the minimum
gap $g$ and local slope $\kappa$ are treated as constants.
To leading adiabatic order, the local upper-state
admixture has weight $\dot q^2K_q(q)$, with
\begin{equation}
K_q(q)
=\frac{\hbar^2g^2\kappa^2}
{4[g^2+\kappa^2(q-q_*)^2]^3}.
\label{eq:local-kernel}
\end{equation}
For monotonic transport between fixed endpoints,
minimizing $J_a=\int_0^\tau\dot q^2K_q\,dt$
at fixed duration $\tau$ gives $|\dot q|\propto K_q^{-1/2}$,
slowing the passage near the anticrossing and accelerating
it as the gap opens.
Below, we use $z=2t/\tau-1$, with $t=0$ at entry
into the crossing region.

For bucket-brigade shuttling, the effective parameters
of Eq.~\eqref{eq:bucket-orbital} give the local LA sweep
across $\epsilon_b\pm d_\epsilon$,
\begin{equation}
\epsilon_{\rm LA}^{\rm loc}(t)
=\epsilon_b+
\frac{g_bd_\epsilon z}
{\sqrt{g_b^2+\kappa_b^2d_\epsilon^2(1-z^2)}}.
\label{eq:la_wave}
\end{equation}
The corresponding tunnel pulse follows the prescribed
gate path,
$t_{c,{\rm LA}}^{\rm loc}(t)
=t_m\cos^2[\pi\epsilon_{\rm LA}^{\rm loc}(t)/(2\epsilon_m)]$.
Valley and spin corrections shift the crossing and
modify its gap, thereby determining the position and
characteristic detuning width $g_b/\kappa_b$
of the slow passage.

For conveyor-mode shuttling, the parameters of
Eq.~\eqref{eq:conveyor-lz} give the local LA velocity
across $X_c\pm d_X$,
\begin{equation}
v_{\rm LA}^{\rm loc}(t)
=\frac{
2g_cd_X(g_c^2+\alpha_c^2d_X^2)
}{
\tau[g_c^2+\alpha_c^2d_X^2(1-z^2)]^{3/2}
}.
\label{eq:la-local-conveyor-main}
\end{equation}
In the leading electronic approximation,
$g_c=2|\Delta(X_c)|$ and
$\alpha_c=2|\partial_X\Delta(X_c)|
=g_c|\partial_X\varphi(X_c)|$
at a nonzero gap minimum, with
$\Delta=|\Delta|e^{i\varphi}$.
The velocity therefore reflects both the valley splitting
and the spatial rotation of the valley eigenstates,
with the slowest passage at $X_c$ over a characteristic
spatial scale $g_c/\alpha_c$.
These expressions treat the effective parameters as
velocity independent, with motion-induced corrections
evaluated at a fixed local reference velocity when retained.

The numerical LA reference used to initialize PMP is
constructed from $\hat H_e$ along the full device path.
Further details are given in the End Matter and
Sec.~III of the SM~\cite{SupplementalMaterial}.

\begin{figure}[!t]
    \centering
    \includegraphics[width=\columnwidth]{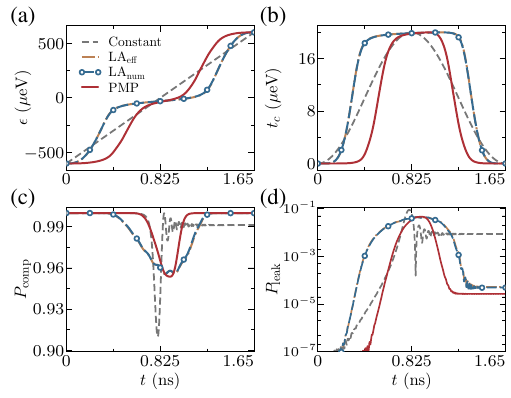}
    \caption{Bucket-brigade shuttling over $T=1.65\,\mathrm{ns}$.
    (a) Detuning $\epsilon(t)$ and (b) tunnel coupling $t_c(t)$
    for constant-rate (gray dashed), effective-model LA
    ($\mathrm{LA}_{\rm eff}$, brown dash-dotted),
    numerical LA ($\mathrm{LA}_{\rm num}$, blue dashed
    with open circles), and PMP (red solid) controls.
    (c) Computational-subspace population $P_{\mathrm{comp}}$
    and (d) leakage $P_{\mathrm{leak}}=1-P_{\mathrm{comp}}$
    during transport, shown for a representative $+x$ spin
    input and a single noise realization.
    All protocols follow the same gate path at the same
    total duration.}
    \label{fig:bucket_dynamics}
\end{figure}

\begin{figure}[!t]
    \centering
    \includegraphics[width=\columnwidth]{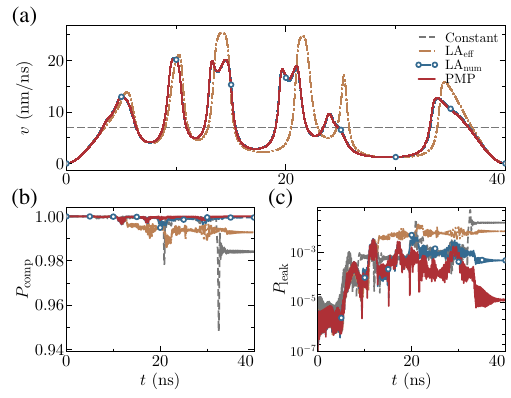}
    \caption{Conveyor-mode shuttling over $T=40\,\mathrm{ns}$.
    (a) Well velocity $v(t)$,
    (b) computational-subspace population $P_{\mathrm{comp}}$,
    and (c) leakage $P_{\mathrm{leak}}=1-P_{\mathrm{comp}}$
    for constant-rate (gray dashed),
    effective-model LA ($\mathrm{LA}_{\rm eff}$,
    brown dash-dotted), numerical LA
    ($\mathrm{LA}_{\rm num}$, blue dashed with open circles),
    and PMP (red solid) controls.
    The population dynamics are shown for a representative
    $+x$ spin input and a single noise realization.
    All protocols follow the same gate path at the same
    total duration.}
    \label{fig:conveyor_dynamics}
\end{figure}
\textit{Numerical results---}Figures~\ref{fig:bucket_dynamics} and
\ref{fig:conveyor_dynamics} compare the control waveforms
and transfer dynamics.
Constant-rate transport gives a linear detuning sweep
for bucket-brigade shuttling and a constant well velocity
for conveyor-mode shuttling.
Effective-model LA uses the spin-averaged local susceptibility,
while numerical LA uses the spectrum and couplings of
$\hat H_e$ along the full path and initializes PMP.
All protocols share the gate path and duration and are
evaluated with the full eight-level dynamics under noise
and dissipation.
Infidelities are averaged over the six spin inputs and
the optimization noise ensemble.

Figures~\ref{fig:bucket_dynamics}(a) and
\ref{fig:bucket_dynamics}(b) show the bucket-brigade
control waveforms for $T=1.65\,\mathrm{ns}$.
A dominant charge anticrossing near the middle of the
gate path produces the effective-model susceptibility
peak in Fig.~\ref{fig:em_susceptibilitie}(a)
in the End Matter.
The two LA waveforms nearly coincide, slowing the
detuning sweep near the crossing and maintaining
a large tunnel coupling before accelerating toward
the endpoints.
PMP reshapes the passage through the crossing and
shortens the interval of large tunnel coupling.
Both LA and PMP substantially suppress the final leakage
relative to constant-rate transport
[Fig.~\ref{fig:bucket_dynamics}(d)].
The mean transfer infidelities are $1.73\times10^{-4}$
and $1.67\times10^{-4}$ for $\mathrm{LA}_{\rm eff}$
and $\mathrm{LA}_{\rm num}$, respectively, and decrease
to $6.07\times10^{-5}$ with PMP, a further reduction
by a factor of about $2.7$ at the same duration.
For LA and PMP, the computational-subspace population
falls to about $0.96$ during the passage and recovers
near the endpoint [Fig.~\ref{fig:bucket_dynamics}(c)].
The high terminal fidelity thus accompanies substantial
population recovery following transient excitation.

\begin{figure}
    \centering
    \includegraphics[width=\columnwidth]{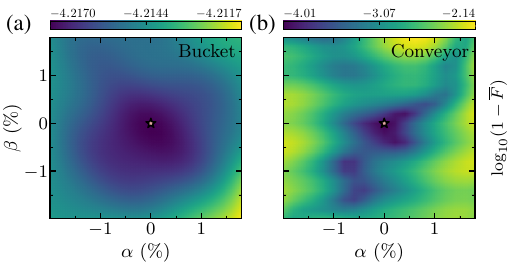}
    \caption{Two-dimensional sections of the control landscape near
    the PMP solutions for (a) bucket-brigade and
    (b) conveyor-mode shuttling.
    Stars mark $\alpha=\beta=0$ in
    $\theta=\theta_{\rm PMP}+\alpha d_1+\beta d_2$.
    The directions $d_1$ and $d_2$ are orthonormal under
    a metric measuring time-weighted relative changes in
    segment durations at the PMP solution.
    The coordinates $\alpha$ and $\beta$ are in percent.
    Colors show $\log_{10}(1-\bar F)$ on separate scales.
    The gate path, duration, device, and noise samples are
    fixed, with a common phase correction optimized over
    all six inputs and noise realizations at each point.}
    \label{fig:landscapes}
\end{figure}

For conveyor-mode shuttling, spatial variations in valley
coupling produce several low-gap regions, with the largest
effective-model susceptibility peak toward the end of
the path (Fig.~\ref{fig:em_susceptibilitie}
in the End Matter).
The LA velocity profiles accordingly consist of fast
segments separated by slow passages, as shown in
Fig.~\ref{fig:conveyor_dynamics}(a) for
$T=40\,\mathrm{ns}$.
The two LA constructions differ in their velocities
within and between these passages, while PMP largely
preserves the numerical LA profile.
Despite their nearly overlapping velocity curves,
PMP and numerical LA give substantially different
final leakage: approximately $10^{-5}$ and several
$10^{-4}$, respectively, for the displayed trajectory
[Fig.~\ref{fig:conveyor_dynamics}(c)].
The six-state mean infidelity decreases from
$5.86\times10^{-3}$ for $\mathrm{LA}_{\rm eff}$
to $7.49\times10^{-4}$ for $\mathrm{LA}_{\rm num}$
and $9.78\times10^{-5}$ for PMP, a further reduction
by a factor of about $7.7$ at the same duration.
These results show that numerical LA captures the
principal slow passages, while the final spin-transfer
fidelity remains sensitive to finer adjustments
of the velocity profile.

Figure~\ref{fig:landscapes} shows two-dimensional sections
of the control landscape near the PMP solutions.
The common phase correction is optimized at each point.
The bucket infidelity remains near $6.1\times10^{-5}$
throughout the displayed range
[Fig.~\ref{fig:landscapes}(a)], while the conveyor
infidelity varies from approximately $10^{-4}$ to $10^{-2}$
[Fig.~\ref{fig:landscapes}(b)].
These results indicate that conveyor transfer is more
sensitive to comparable relative timing perturbations
within the sampled control plane, even after phase
recalibration.

\textit{Conclusions and outlooks---}Our results show that refining a local
adiabatic waveform at fixed transport duration improves the final
spin-transfer fidelity in both bucket-brigade and conveyor-mode
shuttling. Building on adiabatic pulse shaping for interdot
transfer and velocity control in regions
of small valley splitting, we describe isolated
charge and valley anticrossings within a common Landau--Zener model.
For an isolated crossing, PMP gives an analytic LA waveform
that minimizes the time integral of the leading-order
excited-state admixture.
Starting from the numerical LA reference, PMP reduces
the mean transfer infidelity below $10^{-4}$ in both
modeled devices under noise and dissipation,
with the mean taken over the six spin inputs and
the optimization noise ensemble.
The local spectrum thus identifies where transport should slow,
while the final spin fidelity guides finer adjustments to the
speed through and between these regions.

The present framework can be extended in several directions.
Incorporating measured noise spectra and finite control
bandwidth would facilitate experimental implementation~\cite{Koch2022}.
The framework can also be adapted to GaAs electron and Ge hole
spin qubits using material-specific Hamiltonians and noise
models~\cite{Fujita2017,vanRiggelenDoelman2024}, and to
singlet--triplet encodings by incorporating many-body dynamics
and logical fidelity~\cite{Burkard2023}.
More broadly, extending the susceptibility and fidelity objective
to the relevant motional and internal states may allow similar
control of neutral-atom and trapped-ion
transport~\cite{Bluvstein2022Transport,Walther2012Transport}.

The research is supported by the National Natural Science Foundation of China (No. 12574082, No. E31Q02BG), the Chinese Academy of Sciences (No. E0SEBB11, No. E27RBB11), Quantum Science and Technology-National Science and Technology Major Project (No. 2021ZD0302300) and Chinese Academy of Sciences Project for Young Scientists in Basic Research (YSBR-090).

\textit{Data availability---}The data and code supporting the
numerical results of this work are available in
Ref.~\cite{Dong2026CodeData}.

\bibliography{references}
\nocite{Bravyi2011,Breuer2002,Gautier2025,Alvermann2011,
DegliEsposti2024Noise,Connors2022Noise,
Hollmann2020Relaxation,Penthorn2020Valley,
Virtanen2020,Johansson2013}

\clearpage
\section*{End Matter}

\textit{Effective models---}Near an isolated avoided crossing, we retain the two states
forming the crossing and eliminate the energetically separated
states. For the projected block Hamiltonian, the second-order
Schrieffer--Wolff result is
\begin{equation}
\begin{aligned}
 &\hat H=\begin{pmatrix}\hat A&\hat V\\
              \hat V^\dagger&\hat B\end{pmatrix},\\
 &\hat H_{\rm eff}=\hat A+\delta\hat H,\qquad
 \delta\hat H=\tfrac12(\hat S\hat V^\dagger+\hat V\hat S^\dagger),
\end{aligned}
\label{eq:em-block-reduction}
\end{equation}
where $\hat A\hat S-\hat S\hat B=\hat V$.
The block separation is large compared with the mixing amplitudes.
In the eigenbases of $\hat A$ and $\hat B$, the correction is
\begin{equation}
 (\delta H)_{ab}=\frac12\sum_n V_{an}V_{nb}
 \left(\frac{1}{E_a-E_n}+\frac{1}{E_b-E_n}\right).
\label{eq:em-virtual-transitions}
\end{equation}
Transforming this result to the retained basis gives the
parameter shifts below.

For bucket-brigade transfer, we retain the local valley ground
states $\ket{g_L}$ and $\ket{g_R}$ for spin $\sigma=\pm1$.
Their effective detuning and tunnel amplitude are
\begin{equation}
\begin{aligned}
 \tilde\epsilon_\sigma={}&\epsilon-\tfrac12\Delta E_v
 +\tfrac{\sigma}{2}\Delta E_Z-\sigma\Delta\delta_{vZ}\\
 &+\delta H_{LL,\sigma}-\delta H_{RR,\sigma},\\
 \tilde t_\sigma={}&t_c\cos\tfrac{\varphi_L-\varphi_R}{2}\\
 &-\Re[D_{LR}e^{-i(\varphi_L+\varphi_R)/2}]
 +\delta H_{LR,\sigma}.
\end{aligned}
\label{eq:em-bucket-parameters}
\end{equation}
The differences are left-dot values minus right-dot values,
and $D_{LR}$ is the interdot valley matrix element.
The tunnel amplitude uses the local ground-state spinor
$(e^{i\varphi_i/2},-e^{-i\varphi_i/2})^{\mathsf T}/\sqrt2$.
Valley and Zeeman energy differences shift the charge resonance.
The valley phase and interdot matrix elements modify tunneling,
with virtual transitions contributing to both parameters.

For conveyor-mode transfer, motion of the well and spin--orbit
coupling connect the same orbitals through
$a_c(\hat p/p_o)\hat\sigma_x-\dot X\hat p$, where
$p_o=\sqrt{m_tE_o/2}$.
Expansion to second order in the orbital and spin mixing
amplitudes gives the spin-resolved valley splitting
\begin{equation}
\begin{aligned}
 \widetilde E_{v,\sigma}={}&E_v+2\sigma\delta_{vZ}\\
 &-\frac{4\sigma a_c^2\delta_{vZ}}
 {(E_o-\sigma E_Z)^2-4\delta_{vZ}^2}
 +\frac{2E_v\lambda_{\rm sv}^2}{E_v^2-E_Z^2}.
\end{aligned}
\label{eq:em-valley-splitting}
\end{equation}
The two virtual contributions arise from spin flips accompanied
by orbital or valley excitation, respectively.
Translation contributes the common energy shift
$-m_t\dot X^2/2$ at this order. For $\Delta=|\Delta|e^{i\varphi}$,
the corresponding valley vector is
$\tilde{\bm h}_{c,\sigma}
=\widetilde E_{v,\sigma}(\cos\varphi,-\sin\varphi,0)$.

For either device, a nonzero minimum of $|\bm h(q)|$ satisfies
$\bm h(q_*)\cdot\partial_q\bm h(q_*)=0$.
A fixed rotation aligns these two vectors with orthogonal
Pauli axes, giving
\begin{equation}
 \hat H_{\rm eff}\simeq c(q)\mathbb I+
 \frac{g}{2}\hat\eta_x+\frac{\kappa(q-q_*)}{2}\hat\eta_z,
\label{eq:em-local-model}
\end{equation}
with $g=|\bm h(q_*)|$ and $\kappa=|\partial_q\bm h(q_*)|$.
The plotted $\mathrm{LA}_{\rm eff}$ controls use the full
block reduction of $\hat H_0+\hat G/T$ for each spin branch,
including couplings within $\hat B$. This fixes the conveyor
reference velocity at $L/T$ and retains additional mixed
contributions through the block denominators.
Section~I of the SM~\cite{SupplementalMaterial}
derives the full parameter corrections, including scalar
shifts and moving-basis contributions, and compares the
reduced and eight-level spectra to assess the approximations.

\begin{figure}[!t]
    \centering
    \includegraphics[width=0.9\columnwidth]
    {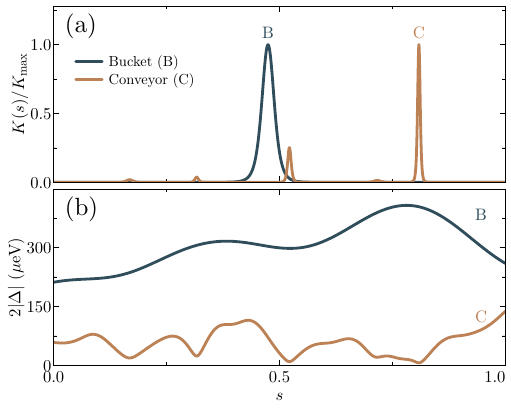}
    \caption{Effective-model susceptibility and valley landscape
    for the bucket-brigade (B) and conveyor-mode (C) devices.
    (a) $K_{\rm eff}(s)$ before regularization, normalized to its
    maximum for each device. (b) Twice the magnitude of the input
    valley field, $2|\Delta(x)|$, along the channel. In the bucket
    device this field enters through its orbital matrix elements.}
    \label{fig:em_susceptibilitie}
\end{figure}

\textit{Local adiabatic control---}For a two-level Hamiltonian in a fixed basis, the leading
upper-state admixture along the lower branch has weight
$\dot q^2K_q$. With instantaneous eigenstates $\ket{\pm}$
and gap $\Omega=|\bm h|$, its susceptibility is
\begin{equation}
 K_q=
 \frac{\hbar^2|\langle+|\partial_q\hat H_2|-\rangle|^2}{\Omega^4}
 =\frac{\hbar^2|\bm h\times\partial_q\bm h|^2}{4|\bm h|^6}.
\label{eq:em-twolevel-kernel}
\end{equation}
This expression relates excitation to the rotation of the
eigenstates and the energy cost of leaving the lower branch.
For the conveyor vector above,
$K_{X,\sigma}=\hbar^2(\partial_X\varphi)^2/
(4\widetilde E_{v,\sigma}^2)$, so spatial phase variations
are weighted more strongly where the valley splitting is small.

For an increasing sweep, write $w=dt/dq>0$ and minimize
$J_a=\int_{q_i}^{q_f}K_q/w\,dq$ at fixed duration $\tau$.
The Pontryagin Hamiltonian is $\mathcal H_a=K_q/w+\mu w$.
The elapsed time is a cyclic variable, so $\mu$ is constant.
Stationarity and the duration constraint give
\begin{equation}
\begin{aligned}
 \dot q_{\rm LA}\sqrt{K_q}&=\gamma,\qquad
 \gamma=\frac{1}{\tau}\int_{q_i}^{q_f}\sqrt{K_q}\,dq,\\
 J_a^{\min}&=\tau\gamma^2
 =\frac{1}{\tau}\left(\int_{q_i}^{q_f}\sqrt{K_q}\,dq\right)^2 .
\end{aligned}
\label{eq:em-la-condition}
\end{equation}
The optimum keeps the leading local admixture equal to
$\gamma^2$ throughout the passage.

For the local Landau--Zener form, introduce the normalized
detuning
$\chi(q)=\kappa(q-q_*)/\sqrt{g^2+\kappa^2(q-q_*)^2}$.
Its derivative satisfies $\sqrt{K_q}\,dq=\hbar\,d\chi/(2g)$,
so $\chi$ advances uniformly along the optimal sweep.
For arbitrary finite endpoints, let $\chi_i=\chi(q_i)$,
$\chi_f=\chi(q_f)$, and
$\chi(t)=\chi_i+(\chi_f-\chi_i)t/\tau$. The closed waveforms are
\begin{equation}
\begin{aligned}
 q_{\rm LA}(t)&=q_*+\frac{g}{\kappa}
                 \frac{\chi(t)}{\sqrt{1-\chi(t)^2}},\\
 \dot q_{\rm LA}(t)&=
 \frac{g(\chi_f-\chi_i)}
 {\kappa\tau[1-\chi(t)^2]^{3/2}},\\
 J_a^{\min}&=\frac{\hbar^2(\chi_f-\chi_i)^2}{4g^2\tau}.
\end{aligned}
\label{eq:em-local-waveforms}
\end{equation}
For $q_{i,f}=q_*\mp d$, these expressions recover the
symmetric waveforms in the main text. The speed at the
crossing is $2gd/[\tau\sqrt{g^2+\kappa^2d^2}]$.
The scales $g_b/\kappa_b$ and $g_c/\alpha_c$ determine the
detuning and spatial widths of the slow passages, respectively.
The bucket tunnel pulse follows $t_c[\epsilon_{\rm LA}(t)]$,
and the conveyor velocity is $\dot X_{\rm LA}(t)$.

For the full path, we average the local Landau--Zener kernels
over the two spin branches within each crossing region,
\begin{equation}
 K_{\rm eff}(s)=\frac12\sum_{\sigma=\pm1}
 \left(\frac{dq}{ds}\right)^2K_{q,\sigma}[q(s)].
\label{eq:em-effective-kernel}
\end{equation}
The duration is imposed once over the entire path.
Neighboring conveyor regions meet at the intervening maxima
of the uncorrected electronic gap.
Figure~\ref{fig:em_susceptibilitie} shows one dominant bucket
peak and several conveyor peaks.
For numerical LA, the four-level electronic Hamiltonian gives
\begin{equation}
 K_{\rm num}(s)=\hbar^2\sum_{n\ne g}
 \frac{|\langle n_e|D_s\hat H_e|g_e\rangle|^2}
 {(E_n^e-E_g^e)^4},
\label{eq:em-electronic-kernel}
\end{equation}
where $D_s\hat H_e=\partial_s\hat H_e+
i[\hat G_e,\hat H_e]/\hbar$ includes the moving orbital basis.
For either kernel, the unconstrained time density is
$w_{\rm LA}(s)=T\sqrt{K(s)}/\int_0^1\sqrt{K(u)}\,du$.
Both references are regularized in a smooth auxiliary path
coordinate before full eight-level evaluation.
Sections~II and III of the SM~\cite{SupplementalMaterial}
detail the control parameterization and adjoint gradients,
and derive the LA waveforms and their regularization, respectively.

\begin{figure}[!t]
    \centering
    \includegraphics[width=\columnwidth]{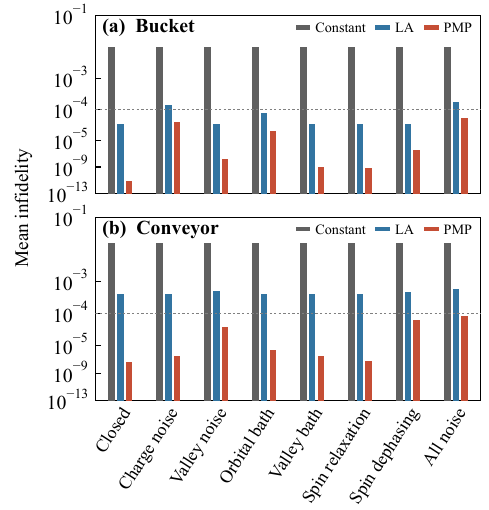}
    \caption{Six-state mean transfer infidelity for
    (a) bucket-brigade and (b) conveyor-mode shuttling.
    Gray, blue, and red bars denote constant-rate, electronic LA,
    and PMP controls, respectively. For each noise condition,
    optimization starts from a previous PMP solution at fixed
    gate path and duration. Closed denotes coherent evolution
    in the static disordered device. All noise includes all
    displayed mechanisms. The vertical axis is logarithmic,
    with closer decade spacing below $10^{-5}$. The horizontal
    line marks $10^{-4}$.}
    \label{fig:noise_performance}
\end{figure}

\textit{Noise dependence---}The constant-rate controls give mean transfer infidelities of
order $10^{-2}$ in both devices [Fig.~\ref{fig:noise_performance}].
Electronic LA reduces the infidelity in every case shown, and
PMP reduces it further. Among the individual mechanisms,
charge noise and orbital relaxation leave the largest residual
errors after optimization in the bucket device. In the conveyor
device, spin dephasing and valley noise give the largest errors.
With all mechanisms present, the mean infidelity over the
optimization ensemble falls below $10^{-4}$ for both devices.
Section~IV of the SM~\cite{SupplementalMaterial}
gives the settings for this comparison and independent
temporal-noise tests at fixed waveforms and phase corrections,
together with convergence checks.
For the main-text controls, independent temporal-noise
tests give mean infidelities of $6.53\times10^{-5}$
and $1.17\times10^{-4}$ for bucket-brigade and
conveyor-mode shuttling, respectively, improving
on numerical LA by factors of approximately
$2.6$ and $5.1$.

\end{document}


\title{Supplemental Material for \textquotedblleft Optimal Control of Spin Qubit Shuttling in Silicon Devices\textquotedblright}
\author{Xiao-Yu Dong}
\affiliation{State Key Laboratory of Semiconductor Physics and Chip Technologies, Institute of Semiconductors, Chinese Academy of Sciences, Beijing 100083, China}
\affiliation{Center of Materials Science and Opto-Electronic Technology, University of Chinese Academy of Sciences, Beijing 100049, China}

\author{Jun-Wei Luo}
\email{jwluo@semi.ac.cn}
\affiliation{State Key Laboratory of Semiconductor Physics and Chip Technologies, Institute of Semiconductors, Chinese Academy of Sciences, Beijing 100083, China}
\affiliation{Center of Materials Science and Opto-Electronic Technology, University of Chinese Academy of Sciences, Beijing 100049, China}

\author{Wen-Long Ma}
\email{wenlongma@semi.ac.cn}
\affiliation{State Key Laboratory of Semiconductor Physics and Chip Technologies, Institute of Semiconductors, Chinese Academy of Sciences, Beijing 100083, China}
\affiliation{Center of Materials Science and Opto-Electronic Technology, University of Chinese Academy of Sciences, Beijing 100049, China}
\maketitle

\raggedbottom
\clubpenalty=3000
\widowpenalty=10000
\displaywidowpenalty=10000
\allowdisplaybreaks[1]
We supplement the model construction and optimal-control framework
of the Letter with the local reductions and their validity tests
(Sec.~\ref{sec:models}), open-system dynamics and adjoint gradients
(Sec.~\ref{sec:control}), the local adiabatic (LA) construction and its relation to
terminal-fidelity optimization (Sec.~\ref{sec:la}), and independent
noise tests and numerical checks (Sec.~\ref{sec:numerical-validation}).

\tableofcontents

\section{Device Hamiltonians and validity of the local reduction}
\label{sec:models}
\label{sec:sm-projection}\label{sec:sm-model-validity}
Interdot tunneling opens a charge anticrossing in the bucket device,
while spatial valley disorder produces the small-gap regions along
the conveyor path. We derive a local two-level description of each
passage and compare it with the full orbital--valley--spin model.

\subsection{Orbital projection and device Hamiltonians}
\label{subsec:sm-device-hamiltonians}
We retain two orbital states, two low-lying silicon valleys, and two
spin states, with Pauli operators $\tau_i$, $\nu_i$, and $\sigma_i$
acting on these subspaces in that order. Transverse confinement
enters through an effective one-dimensional potential and valley field.
In the fixed crystal-valley basis,
$v(\Delta)=\Re\Delta\,\nu_x-\Im\Delta\,\nu_y$, with
$n(\Delta)=v(\Delta)/|\Delta|$ and $E_v=2|\Delta|$.
The local energies
$E_{\zeta\sigma}=\zeta E_v/2+\sigma(E_Z/2+\zeta\delta_{vZ})$,
$\zeta,\sigma=\pm1$, give a difference $4\delta_{vZ}$ between
the Zeeman splittings of the two valleys. Projection onto
orthonormal orbital columns $W(s)$ gives
\begin{equation}
\begin{aligned}
&H_0=W^\dagger H_\ell W,\qquad G=-i\hbar W^\dagger\partial_sW,\\
&H_{\rm phys}=H_0+\dot sG,\qquad H_e=\tfrac12\Tr_\sigma H_0.
\end{aligned}
\label{eq:sm-projection}
\end{equation}
For bucket-brigade transfer, the fixed left and right orbitals give
$G_b=0$. We construct them from unnormalized Gaussian envelopes
$f_j(x)$ centered at $x_L=0$ and $x_R=d_b$, with
$\ell_b^2=\hbar^2/(m_tE_{o,b})$. Symmetric orthogonalization with
their overlap matrix $O$ gives real orthonormal orbitals
$\varphi_L,\varphi_R$. The projected valley field forms a complex
symmetric matrix $D$: its diagonal elements set the local valley
splittings, and its off-diagonal element contributes to tunneling.
Taking $E_{Z,L/R}=E_Z\pm\delta Z_b$, $P_j=\ket j\bra j$, and
the common envelope $e(s)=\sin^2(\pi s)$ for tunneling and spin
mixing, we obtain
\begin{align}
&f_j(x)=e^{-(x-x_j)^2/(2\ell_b^2)},\qquad O_{ij}=\int f_i(x)f_j(x)\,\dd x, \notag\\*
&\varphi_i=\sum_j f_j(O^{-1/2})_{ji},\qquad
D_{ij}=\int\varphi_i(x)\Delta_b(x)\varphi_j(x)\,\dd x.
\label{eq:sm-bucket-projection}\\[2pt]
&H_{0,b}=\frac\epsilon2\tau_z+t_c\tau_x+\sum_{ij}\dyad{i}{j}v(D_{ij})
+\frac{E_Z}2\sigma_z+\frac{\delta Z_b}2\tau_z\sigma_z \notag\\*
&\qquad+\delta_{vZ}\sum_jP_j n(D_{jj})\sigma_z
+a_b\tau_y\sigma_x+\lambda_{\rm sv}\nu_z\sigma_x,
\label{eq:sm-bucket-full}\\[2pt]
&\epsilon(s)=\epsilon_m(2s-1),\qquad t_c(s)=t_me(s), \notag\\*
&a_b(s)=\tfrac12a_{b,0}e(s),\qquad \lambda_{\rm sv}(s)=\lambda_0e(s).
\label{eq:sm-bucket-path}
\end{align}
The detuning and tunnel coupling in Eq.~\eqref{eq:sm-bucket-path}
satisfy $t_c(\epsilon)=t_m\cos^2[\pi\epsilon/(2\epsilon_m)]$.

For conveyor-mode transfer, we use harmonic orbitals centered at
$X=Ls$, with spacing $E_o=\hbar\omega_o$. In the retained basis,
$a=\ket0\bra1$, $P=i(a^\dagger-a)$, $Q=a+a^\dagger$,
$\ell_c^2=\hbar^2/(m_tE_o)$, and $p_o=\hbar/(\sqrt2\ell_c)$.
Translation gives $\partial_X\varphi_n=-\partial_x\varphi_n$,
so $G_c=-Lp_oP$ produces the coupling $-\dot Xp_oP$.
The retained orbitals share an orbital-averaged valley field
$\Delta_c(X)$. Including the Zeeman gradient and spin mixing gives
\begin{equation}
\begin{aligned}
&H_{0,c}=E_oa^\dagger a+v[\Delta_c(Ls)]+\frac{E_Z+\delta Z_c(s-1/2)}2\sigma_z\\
&\quad+\delta_{vZ}n(\Delta_c)\sigma_z+a_c(s)P\sigma_x
+\lambda_{\rm sv}(s)\nu_z\sigma_x,\qquad a_c(s)=a_{c,0}e(s).
\end{aligned}
\label{eq:sm-conveyor-full}
\end{equation}

\begin{figure}[!tbp]
 \centering
 \includegraphics[width=\linewidth]{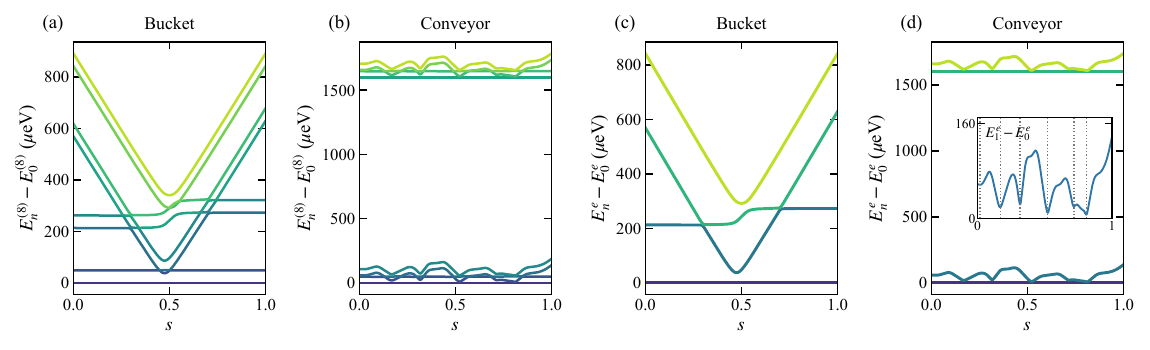}
 \caption{Spectra along the nominal gate paths. (a),(b) Eight-level
 eigenenergies of $H_0(s)$, including valley-dependent Zeeman shifts
 and spin mixing. (c),(d) Four-level electronic eigenenergies of
 $H_e(s)=\operatorname{Tr}_\sigma H_0(s)/2$. Energies in each panel
 are measured from its instantaneous ground state. Panels (a),(c)
 show the bucket and panels (b),(d) the conveyor.
 The inset resolves the lowest conveyor electronic gap; dotted lines
 locate the six crossing centers used in the local reduction.
 These instantaneous spectra describe $H_0$; the connection $G$
 enters the reference Hamiltonian and dynamical propagation through
 their specified velocities.}
 \label{fig:sm-spectra}
\end{figure}

Spatial valley disorder is represented by a circular complex Gaussian
fluctuation $\delta\Delta(x)$ about the mean $\mu_v/2$.
Orbital averaging reduces the variance of the bucket matrix elements.
We therefore use $\Delta_b(x)=\mu_v/2+r_b\delta\Delta(x)$, with
$r_b^{-2}=\tfrac12\sum_j\int dx\,dx'|\varphi_j(x)|^2
|\varphi_j(x')|^2e^{-(x-x')^2/(2\ell_v^2)}$, to set the site-averaged
variance of $D_{jj}$ to $\sigma_v^2$.
The conveyor field $\Delta_c(x)=\mu_v/2+\delta\Delta(x)$ already
includes orbital averaging. The underlying fluctuations satisfy
\begin{equation}
\begin{aligned}
&\mathbb E\qty[\delta\Delta(x)\delta\Delta^*(x')]=\sigma_v^2e^{-(x-x')^2/(2\ell_v^2)},\\
&\mathbb E\qty[\delta\Delta(x)\delta\Delta(x')]=0.
\end{aligned}
\label{eq:sm-spatial-field}
\end{equation}
We use the fixed spatial realizations and device parameters of the
Letter, listed in Table~\ref{tab:parameters-settings}(a).
Figure~\ref{fig:sm-spectra} shows a dominant charge anticrossing
for bucket transfer and several valley-gap minima for the conveyor.
These features determine the doublets retained in the local reduction.

\subsection{Perturbative reduction and local Landau--Zener models}
\label{subsec:sm-local-reduction}
To describe an isolated anticrossing, we retain its doublet with
projector $P$ and eliminate the remaining states in $Q=I-P$.
For a fixed spin branch, the retained states are
$\ket{Lg,\sigma},\ket{Rg,\sigma}$ for the bucket and the two
crystal valleys in $\ket{0,\sigma}$ for the conveyor.
Writing the Hamiltonian in blocks $A$, $B$, and $V$ for the retained
doublet, six eliminated states, and their coupling, respectively,
we apply a Schrieffer--Wolff (SW) transformation and expand
$e^{\mathcal S}He^{-\mathcal S}$ to second
order~\cite{Bravyi2011}. Canceling the first-order interblock coupling
determines $S$ through a Sylvester equation. In the eigenbases of
$A$ and $B$, the solution explicitly resolves the virtual transitions:
\begin{align}
&H=\mqty(A&V\\V^\dagger&B),\qquad
\mathcal S=\mqty(0&S\\-S^\dagger&0), \notag\\*
&AS-SB=V,\qquad H_{\rm eff}=A+\tfrac12\qty(SV^\dagger+VS^\dagger).
\label{eq:sm-expanded-block}\\[2pt]
&S_{an}=\frac{V_{an}}{E_a-E_n}, \notag\\*
&(\delta H)_{ab}=\frac12\sum_{n\in Q}V_{an}V_{nb}
\qty(\frac1{E_a-E_n}+\frac1{E_b-E_n}).
\label{eq:sm-sw-elements}
\end{align}

For the bucket, we use the local valley eigenstates
$u_{j\zeta}=(e^{i\varphi_j/2},\zeta e^{-i\varphi_j/2})^{\mathsf T}/\sqrt2$
of $D_{jj}=|D_{jj}|e^{i\varphi_j}$, with $\zeta_g=-1$ and $\zeta_e=1$.
This basis makes the relative valley phase explicit. Denoting site
averages by bars and left-minus-right differences by $\Delta E$,
we define $\delta\varphi=\varphi_L-\varphi_R$ and
$D_\varphi=D_{LR}e^{-i(\varphi_L+\varphi_R)/2}$.
The matrix elements then give the branch energies, detunings,
and valley-preserving and valley-changing tunnel amplitudes,
\begin{equation}
\begin{aligned}
&c_{\zeta\sigma}=\zeta\bar E_v/2+\sigma\bar E_Z/2+\sigma\zeta\bar\delta_{vZ},\\
&\epsilon_{\zeta\sigma}=\epsilon+\zeta\Delta E_v/2+\sigma\Delta E_Z/2+\sigma\zeta\Delta\delta_{vZ},\\
&t_{g,e}=t_c\cos(\delta\varphi/2)\mp\Re D_\varphi,\\
&v_{LR,RL}=t_c\sin(\delta\varphi/2)\mp\Im D_\varphi.
\end{aligned}
\label{eq:sm-expanded-bucket-parameters}
\end{equation}
These matrix elements determine the retained block
$A=c_{g\sigma}I+\bm a\cdot\bm\tau$, with
$\bm a=(t_g,0,\epsilon_{g\sigma}/2)$. To resolve the virtual processes,
we separate the eliminated space into the branches
$j=(e,\sigma),(g,-\sigma),(e,-\sigma)$, each described by
$B_j=c_jI+t_j\tau_x+\epsilon_j\tau_z/2$. They correspond to a valley
flip, a spin flip, and a simultaneous valley and spin flip.
Projection onto these branches gives the coupling blocks
\begin{align}
&V_{e\sigma}=\mqty(0&-iv_{LR}\\iv_{RL}&0), \notag\\*
&V_{g,-\sigma}=a_b\cos(\delta\varphi/2)\tau_y, \notag\\*
&V_{e,-\sigma}=\lambda_{\rm sv}I-a_b\sin(\delta\varphi/2)\tau_x.
\label{eq:sm-bucket-coupling-blocks}
\end{align}
Diagonalizing each $B_j$ resolves its two hybridized orbital states,
with splitting $\Omega_j$, energies $E_{jr}$, and projectors $P_{jr}$.
For $r=\pm1$, the decomposition $B_j=\sum_rE_{jr}P_{jr}$ is
\begin{equation}
\begin{aligned}
&\Omega_j=\sqrt{\epsilon_j^2+4t_j^2},\qquad E_{jr}=c_j+r\Omega_j/2,\\
&P_{jr}=\tfrac12\qty[I+r(2t_j\tau_x+\epsilon_j\tau_z)/\Omega_j].
\end{aligned}
\label{eq:sm-bucket-projectors}
\end{equation}
Multiplying $AS_j-S_jB_j=V_j$ by $P_{jr}$ gives
$(A-E_{jr}I)S_jP_{jr}=V_jP_{jr}$. The identity
$(\bm a\cdot\bm\tau)^2=|\bm a|^2I$ then allows us to invert
$A-E_{jr}I$ explicitly. With $\Delta_{jr}=c_{g\sigma}-E_{jr}$ and
$\mathcal D_{jr}=\Delta_{jr}^2-|\bm a|^2$, we obtain $S_j$ and
introduce the Pauli components needed for the energy corrections:
\begin{align}
&(A-E_{jr}I)^{-1}=\frac{\Delta_{jr}I-\bm a\cdot\bm\tau}{\mathcal D_{jr}}, \notag\\*
&S_j=\sum_r\frac{\Delta_{jr}I-\bm a\cdot\bm\tau}{\mathcal D_{jr}}V_jP_{jr}, \notag\\*
&V_jP_{jr}V_j^\dagger=m_{0,jr}I+m_{x,jr}\tau_x+m_{z,jr}\tau_z.
\label{eq:sm-bucket-resolvent}
\end{align}
Using the coupling blocks in Eq.~\eqref{eq:sm-bucket-coupling-blocks}
and writing $c_\varphi=\cos(\delta\varphi/2)$ and
$s_\varphi=\sin(\delta\varphi/2)$, the three products are
\begin{subequations}
\label{eq:sm-bucket-channel-coefficients}
\begin{align}
&V_{e\sigma}P_{e\sigma,r}V_{e\sigma}^\dagger
=\frac14\qty[v_{LR}^2+v_{RL}^2
-\frac{r\epsilon_{e\sigma}}{\Omega_{e\sigma}}(v_{LR}^2-v_{RL}^2)]I
-\frac{rt_ev_{LR}v_{RL}}{\Omega_{e\sigma}}\tau_x \notag\\*
&\hphantom{V_{e\sigma}P_{e\sigma,r}V_{e\sigma}^\dagger=}\,+\frac14\qty[v_{LR}^2-v_{RL}^2
-\frac{r\epsilon_{e\sigma}}{\Omega_{e\sigma}}(v_{LR}^2+v_{RL}^2)]\tau_z.
\label{eq:sm-bucket-valley-channel}\\[2pt]
&V_{g,-\sigma}P_{g,-\sigma,r}V_{g,-\sigma}^\dagger
=\frac{a_b^2c_\varphi^2}{2}
\qty[I-\frac{r}{\Omega_{g,-\sigma}}(2t_g\tau_x+\epsilon_{g,-\sigma}\tau_z)].
\label{eq:sm-bucket-spin-channel}\\[2pt]
&V_{e,-\sigma}P_{e,-\sigma,r}V_{e,-\sigma}^\dagger
=\qty[\frac{\lambda_{\rm sv}^2+a_b^2s_\varphi^2}{2}
-\frac{2rt_e\lambda_{\rm sv}a_bs_\varphi}{\Omega_{e,-\sigma}}]I 
+\qty[\frac{rt_e(\lambda_{\rm sv}^2+a_b^2s_\varphi^2)}{\Omega_{e,-\sigma}}
-\lambda_{\rm sv}a_bs_\varphi]\tau_x \notag\\*
&\hphantom{V_{e,-\sigma}P_{e,-\sigma,r}V_{e,-\sigma}^\dagger=}\,+\frac{r\epsilon_{e,-\sigma}(\lambda_{\rm sv}^2-a_b^2s_\varphi^2)}{2\Omega_{e,-\sigma}}\tau_z.
\label{eq:sm-bucket-mixed-channel}
\end{align}
\end{subequations}
The coefficients of $I$, $\tau_x$, and $\tau_z$ define
$m_{0,jr}$, $m_{x,jr}$, and $m_{z,jr}$, respectively.
Substitution into Eq.~\eqref{eq:sm-expanded-block} gives the
corrected scalar energy, detuning, and tunnel amplitude below.
The terms proportional to $a_b\lambda_{\rm sv}$ describe interference
between the two spin-flip paths, and
$\bm h_{b\sigma}=(2\tilde t_\sigma,0,\tilde\epsilon_\sigma)$ sets the
local gap. These expressions resolve the three virtual branches;
the numerical $2+6$ reduction includes their mutual couplings
through the complete block $B$:
\begin{equation}
\begin{aligned}
&\tilde c_\sigma=c_{g\sigma}+\sum_{jr}
\frac{\Delta_{jr}m_{0,jr}-t_gm_{x,jr}-\epsilon_{g\sigma}m_{z,jr}/2}{\mathcal D_{jr}},\\
&\tilde\epsilon_\sigma=\epsilon_{g\sigma}+\sum_{jr}
\frac{2\Delta_{jr}m_{z,jr}-\epsilon_{g\sigma}m_{0,jr}}{\mathcal D_{jr}},\\
&\tilde t_\sigma=t_g+\sum_{jr}
\frac{\Delta_{jr}m_{x,jr}-t_gm_{0,jr}}{\mathcal D_{jr}}.
\end{aligned}
\label{eq:sm-bucket-corrections}
\end{equation}

For the conveyor, we evaluate the virtual transitions in the local
basis $\ket{n,\zeta,\sigma}$, with $E_Z$ denoting $E_Z(s)$.
At a fixed reference velocity $v$, orbital motion and spin mixing
couple a retained state to $\ket{1,\zeta,\sigma}$,
$\ket{1,\zeta,-\sigma}$, and $\ket{0,-\zeta,-\sigma}$.
Their matrix elements and energy denominators give
$\delta E_{\zeta\sigma}$. Its valley average and difference determine
the scalar shift and corrected splitting. Writing
$\Delta_c=|\Delta_c|e^{i\varphi}$, we find
\begin{align}
&\mel{1}{H}{0}=i(a_c\sigma_x-p_ovI),\qquad
\mel{0,-\zeta,-\sigma}{H}{0,\zeta,\sigma}=\lambda_{\rm sv}.
\label{eq:sm-conveyor-virtual-couplings}\\[2pt]
&\delta E_{\zeta\sigma}=-\frac{p_o^2v^2}{E_o}
-\frac{a_c^2}{E_o-\sigma E_Z-2\sigma\zeta\delta_{vZ}}
+\frac{\lambda_{\rm sv}^2}{\zeta E_v+\sigma E_Z}.
\label{eq:sm-conveyor-shifts}\\[2pt]
&\tilde c_\sigma=\frac{\sigma E_Z}{2}-\frac{m_tv^2}{2}
-\frac{a_c^2(E_o-\sigma E_Z)}{(E_o-\sigma E_Z)^2-4\delta_{vZ}^2}
+\frac{\sigma E_Z\lambda_{\rm sv}^2}{E_Z^2-E_v^2}, \notag\\*
&\widetilde E_{v,\sigma}=E_v+2\sigma\delta_{vZ}
-\frac{4\sigma a_c^2\delta_{vZ}}{(E_o-\sigma E_Z)^2-4\delta_{vZ}^2}
+\frac{2E_v\lambda_{\rm sv}^2}{E_v^2-E_Z^2}, \notag\\*
&\tilde{\bm h}_{c\sigma}=\widetilde E_{v,\sigma}(\cos\varphi,-\sin\varphi,0).
\label{eq:sm-conveyor-corrections}
\end{align}

The energy denominators identify the separations required for weak
orbital and spin--valley mixing. Motion alone gives the common shift
$-m_tv^2/2$. To resolve its interplay with spin mixing at higher
order, we first eliminate the excited orbital to leading order in
$E_o^{-1}$. This gives
$\delta H_o=-(p_o^2v^2+a_c^2)I/E_o+b\sigma_x$, with
$b=2p_ova_c/E_o$. Eliminating the opposite-spin branch then produces
a transverse valley correction. Within this sequential approximation,
the $b\lambda_{\rm sv}$ and $b^2$ terms are third and fourth order
in the original couplings:
\begin{equation}
\begin{aligned}
&c_\sigma^{\rm seq}=\frac{\sigma E_Z}{2}-\frac{p_o^2v^2+a_c^2}{E_o}
+\frac{\sigma E_Zb^2}{E_Z^2-4\delta_{vZ}^2}
+\frac{\sigma E_Z\lambda_{\rm sv}^2}{E_Z^2-E_v^2},\\
&E_{v,\sigma}^{\rm seq}=E_v+2\sigma\delta_{vZ}
-\frac{4\sigma b^2\delta_{vZ}}{E_Z^2-4\delta_{vZ}^2}
+\frac{2E_v\lambda_{\rm sv}^2}{E_v^2-E_Z^2},\\
&h_{z,\sigma}^{\rm seq}=2\sigma b\lambda_{\rm sv}E_Z
\qty(\frac1{E_Z^2-4\delta_{vZ}^2}+\frac1{E_Z^2-E_v^2}).
\end{aligned}
\label{eq:sm-sequential-conveyor}
\end{equation}

For time-dependent transport, the transformation
$e^{\mathcal S(t)}$ gives
\begin{equation}
H'=e^{\mathcal S}He^{-\mathcal S}
+i\hbar(\partial_t e^{\mathcal S})e^{-\mathcal S},
\label{eq:sm-time-dependent-transformation}
\end{equation}
where dots below denote physical-time derivatives.
For an instantaneous generator $S_0$ satisfying
$AS_0-S_0B=V$, the retained block through second order is
\begin{equation}
H'_P=A+\frac12(S_0V^\dagger+VS_0^\dagger)
+\frac{i\hbar}{2}
(\dot S_0S_0^\dagger-S_0\dot S_0^\dagger).
\label{eq:sm-instantaneous-retained-block}
\end{equation}
The leading residual off-diagonal term is $i\hbar\dot S_0$.
Including this term in the decoupling condition determines
a dynamical generator $S$. To second order, we obtain
\begin{align}
&AS-SB-i\hbar\dot S=V, \notag\\*
&H_{\rm eff}=A+\frac12(SV^\dagger+VS^\dagger)
\label{eq:sm-dynamical-retained-block}
\end{align}
Here, $S$ incorporates the time dependence, with weak interblock
mixing and sufficiently slow variation required for the expansion.
The effective-model reference uses the instantaneous reduction of
$H_0+G/T$ at $\dot s=1/T$; the eight-level propagation uses each
waveform's velocity.

To obtain the local Landau--Zener (LZ) model, we expand the effective
vector about a nonzero gap minimum $q_*$. The minimum condition
$\bm h(q_*)\cdot\partial_q\bm h(q_*)=0$ makes the vector and its
tangent orthogonal, so a fixed basis rotation gives
\begin{equation}
\begin{aligned}
&H_2(q)\simeq c(q)I+\frac g2\eta_x+\frac{\kappa(q-q_*)}{2}\eta_z,\\
&g=\abs{\bm h(q_*)},\qquad\kappa=\abs{\partial_q\bm h(q_*)}>0.
\end{aligned}
\label{eq:sm-lz}
\end{equation}
This gives $(g_b,\kappa_b)$ for $q=\epsilon$ and $(g_c,\alpha_c)$
for $q=X$. In the leading electronic conveyor model,
$g_c=2|\Delta_c(X_c)|$ and
$\alpha_c=2|\partial_X\Delta_c(X_c)|=g_c|\partial_X\varphi(X_c)|$.
The spatial rotation of the valley eigenstates thus sets the local
slope at a gap minimum.
\begin{figure}[!b]
 \centering
 \includegraphics[width=0.95\linewidth]{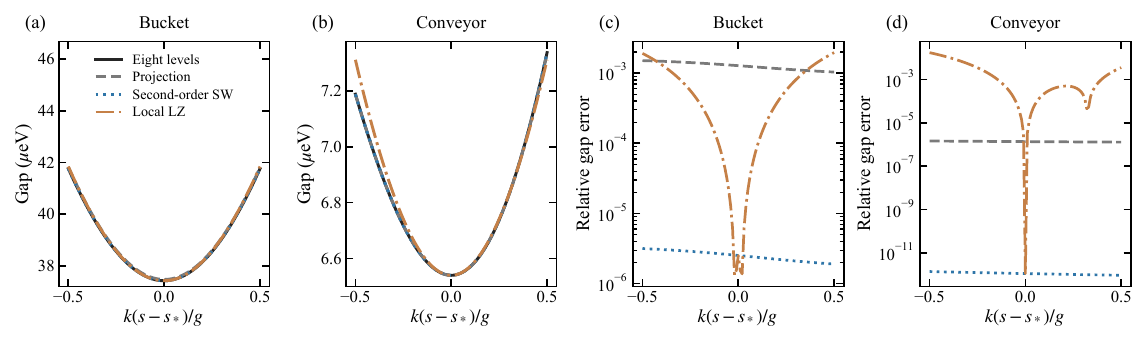}
 \caption{Local spectral accuracy for the bucket and final conveyor crossings
 ($\sigma=+1$). (a),(b) Doublet splittings from the eight-level model,
 projection, SW reduction, and local LZ approximation. (c),(d) Relative
 errors, Eq.~\eqref{eq:sm-gap-validation}. Distance from the gap minimum
 is normalized by its local width. All calculations include $G/T$;
 Table~\ref{tab:sm-model-validation} covers both spins and all crossings.}
 \label{fig:sm-model-validation}
\end{figure}
\subsection{Validity of the local reduction and orbital truncation}
\label{subsec:sm-reduction-validity}
We test these reductions by comparing the gaps obtained from direct
projection, the complete $2+6$ SW transformation, and the local LZ
model with exact diagonalization of $H_0+G/T$. The exact
doublet is selected by the largest overlap with the retained subspace.
For each spin branch, we examine the central window
$|s-s_*|\leq g/(2k)$ within the corresponding crossing region,
where $k=|\partial_s\bm h(s_*)|$ gives the characteristic width $g/k$.
The relative gap error measures the accuracy of the spectrum,
and the retained weight measures mixing with the eliminated states:
\begin{equation}
\begin{aligned}
&e_{\rm gap}^{(a)}(s)=\frac{\abs{\Omega_a(s)-\Omega_{\rm exact}(s)}}{\Omega_{\rm exact}(s)},\\
&w_P(s)=\min_{n\in\text{selected doublet}}\mel{\psi_n}{P}{\psi_n}.
\end{aligned}
\label{eq:sm-gap-validation}
\end{equation}

\begin{table}[!tbp]
 \centering
 \caption{Accuracy of the local reductions at the nominal crossings.
 The center $s_*$ and minimum gap $g$ are averaged over the two
 spin branches. The remaining columns give maxima over both
 branches and their sampled windows. $\|S\|_2$ measures interblock
 mixing. Relative errors refer to the full eight-level doublet.
 The first conveyor SW error is at numerical roundoff.}
 \label{tab:sm-model-validation}
 \begin{tabular}{lrrrrrr}
 \toprule
 Crossing & $s_*$ & $g$ ($\mu$eV) & $\max\|S\|_2$
 & Projection error & SW error & LZ error\\
 \midrule
 Bucket & 0.47452 & 37.428 & $3.19\times10^{-2}$ & $1.51\times10^{-3}$ & $3.21\times10^{-6}$ & $1.96\times10^{-3}$\\
 Conveyor 1 & 0.01936 & 56.902 & $2.53\times10^{-4}$ & $1.67\times10^{-8}$ & $<3\times10^{-13}$ & $8.06\times10^{-2}$\\
 Conveyor 2 & 0.16825 & 18.925 & $1.26\times10^{-3}$ & $1.24\times10^{-6}$ & $4.86\times10^{-12}$ & $6.17\times10^{-3}$\\
 Conveyor 3 & 0.31659 & 23.825 & $4.05\times10^{-3}$ & $9.55\times10^{-6}$ & $2.41\times10^{-10}$ & $5.37\times10^{-3}$\\
 Conveyor 4 & 0.52185 & 9.643 & $3.29\times10^{-3}$ & $1.36\times10^{-5}$ & $3.33\times10^{-10}$ & $3.43\times10^{-2}$\\
 Conveyor 5 & 0.71626 & 20.810 & $3.10\times10^{-3}$ & $6.69\times10^{-6}$ & $1.09\times10^{-10}$ & $4.57\times10^{-2}$\\
 Conveyor 6 & 0.80840 & 6.535 & $9.89\times10^{-4}$ & $1.43\times10^{-6}$ & $4.98\times10^{-12}$ & $1.71\times10^{-2}$\\
 \bottomrule
 \end{tabular}
\end{table}

Figure~\ref{fig:sm-model-validation} and
Table~\ref{tab:sm-model-validation} compare the reductions for both
spin branches. The SW correction reduces the largest bucket gap
error from $1.51\times10^{-3}$ to $3.21\times10^{-6}$; the largest
conveyor error is $3.33\times10^{-10}$. The minimum retained weight
is $0.9990$ across these central windows. Linearization introduces
larger errors, $1.96\times10^{-3}$ for the bucket and
$5.37\times10^{-3}$--$8.06\times10^{-2}$ for the conveyor, reflecting
the curvature of the valley field. These results separate the accuracy
of the two-level reduction from that of its local LZ approximation.
The corresponding LA schedules are compared in Sec.~\ref{sec:la}.

\begin{figure}[!tbp]
 \centering
 \includegraphics[width=0.95\linewidth]{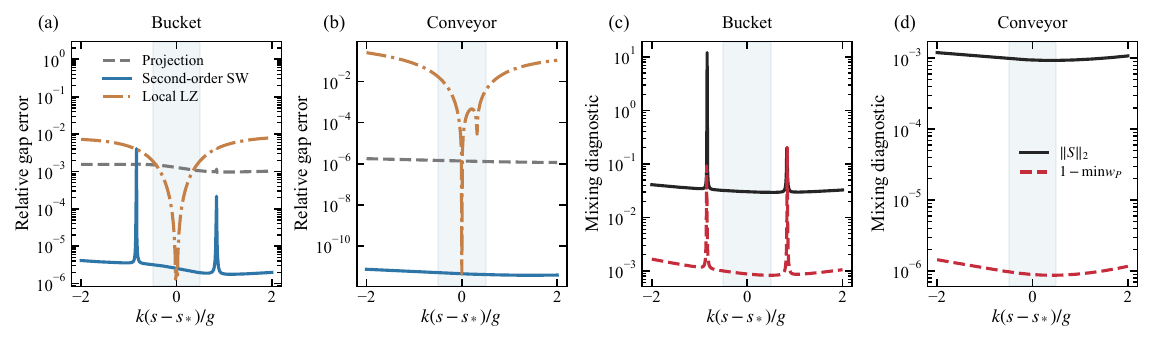}
 \caption{Range of the reduction for the $\sigma=-1$ branch.
 (a),(b) Relative gap errors for the bucket and final conveyor crossing.
 (c),(d) Generator norm and loss of retained weight.
 Shading marks the central window of Table~\ref{tab:sm-model-validation}.
 Interblock resonances increase $\|S\|_2$; local curvature also affects
 the LZ approximation.}
 \label{fig:sm-reduction-range}
\end{figure}

Figure~\ref{fig:sm-reduction-range} extends the test to two local widths.
The bucket interval encounters an opposite-spin branch, producing
peaks in $\|S\|_2$ and loss of retained weight. A larger retained
block describes such resonances. For the final conveyor crossing,
the LZ error grows while interblock mixing remains small, identifying
curvature as the dominant source of local-model error. Scaling only
$V\mapsto\lambda V$ at the crossing gives projection errors of order
$\lambda^2$ and SW errors of order $\lambda^4$, as expected from the
even spectral expansion of the block Hamiltonian.

We also test the orbital truncation by extending the conveyor basis
from two to three and four orbitals, with confinement, valley field,
momentum coupling, waveform, and calibrated phase held fixed.
For closed evolution, projection onto the target electronic state
gives the spin map
$K=\bra{g_e(1)}U(T)\ket{g_e(0)}$, and its six-state fidelity is
\begin{equation}
F_6=\frac{\Tr(K^\dagger K)+\abs{\Tr[R_z^\dagger(\phi)K]}^2}{6}.
\label{eq:sm-orbital-fidelity}
\end{equation}
With four orbitals, the infidelities are
$4.49\times10^{-4}$ (numerical LA) and $4.42\times10^{-6}$ for
controls optimized using the Pontryagin maximum principle (PMP).
The changes relative to two orbitals are below $2\times10^{-11}$,
and populations in the added orbitals remain below $3\times10^{-14}$.
The weak occupation of these states accounts for the accuracy of
the two-orbital description in the specified closed harmonic model.

\FloatBarrier
\section{Environment, spin-transfer fidelity, and optimal control}
\label{sec:control}
\label{sec:noise}\label{sec:fidelity}\label{sec:sm-propagation}
We now include temporal fluctuations and relaxation, define the
spin-transfer objective, and derive its control gradient. Changing
the transport speed affects both the coherent evolution and the
times at which the electron samples the fluctuations.
\subsection{Environment and open-system dynamics}
\label{subsec:sm-open-dynamics}
For each classical noise realization $\xi$, the eight-level density
matrix obeys a conditional master equation. Independent stationary
Gaussian fields describe charge, valley, and Zeeman fluctuations:
\begin{align}
&\dot\rho_\xi=-\frac{i}{\hbar}\comm{H_0+\dot sG+H_{n,\xi}}{\rho_\xi}
+\sum_k\mathcal D[C_k]\rho_\xi, \notag\\*
&\mathcal D[C]\rho=C\rho C^\dagger-\tfrac12\acomm{C^\dagger C}{\rho},
\qquad \overline\rho=\sum_\xi p_\xi\rho_\xi.
\label{eq:sm-conditional-master}\\[2pt]
&H_n(t)=\delta\epsilon(t)Q_c+\delta\Delta_R(t)\nu_x
-\delta\Delta_I(t)\nu_y+\tfrac12\delta E_Z(t)\sigma_z, \notag\\*
&Q_{c,b}=\tau_z/2,\qquad Q_{c,c}=\frac{\ell_cQ}{\sqrt2\ell_Q}.
\label{eq:sm-noise-hamiltonian}
\end{align}
Charge noise changes the bucket detuning or tilts the conveyor well,
while temporal valley fluctuations act on top of the fixed spatial
disorder. Section~\ref{sec:numerical-validation} specifies their
spectra and sampling. For orbital and valley relaxation, we assume
weak coupling to independent thermal reservoirs, initially factorized
from the electron. We use the leading electronic approximation
for dissipation, taking $H_e$ as the system Hamiltonian in the
bath construction. The coherent evolution retains the full
spin-dependent Hamiltonian. When reservoir correlations decay rapidly
compared with relaxation and local Hamiltonian variation, the
Born--Markov and secular approximations give transition-resolved
jumps~\cite{Breuer2002}. We decompose each coupling operator
($a=o,v$) in the instantaneous eigenbasis of $H_e$ and group equal
positive Bohr energies $\mathcal E$ within $\varepsilon_B$, preserving
the identity on spectator states:
\begin{align}
&A_a(\mathcal E)=\sum_{E_n^e-E_m^e=\mathcal E}
\mel{m_e}{A_a}{n_e}\dyad{m_e}{n_e}, \notag\\*
&A_{o,b}=\tau_z,\qquad A_{o,c}=Q,\qquad A_v=\nu_z.\\[2pt]
&C_{a,\downarrow}=\sqrt{\gamma_a(\mathcal E/E_{a,\rm ref})^{n_a}
[n_B(\mathcal E)+1]}A_a(\mathcal E)\otimes I_\sigma, \notag\\*
&C_{a,\uparrow}=\sqrt{\gamma_a(\mathcal E/E_{a,\rm ref})^{n_a}
n_B(\mathcal E)}A_a^\dagger(\mathcal E)\otimes I_\sigma, \notag\\*
&n_B=\frac1{e^{\mathcal E/(k_BT_b)}-1}.
\label{eq:sm-bath-jumps}
\end{align}
Here, $T_b$ is the reservoir temperature, $\gamma_a$ is the rate
scale at $E_{a,\rm ref}$, and $n_a$ sets its energy dependence.
The ratio of upward to downward rates, $e^{-\mathcal E/(k_BT_b)}$,
ensures detailed balance at the electronic transition energies;
the coherent Hamiltonian retains the coupled orbital--valley--spin
dynamics.
For spin relaxation, we use $C_{s,\mp}=\sqrt{\Gamma_\mp}\sigma_\mp$.
An independent quasistatic Zeeman field accounts for the Gaussian
coherence envelope
$\mathbb E e^{-i\delta E_Zt/\hbar}=e^{-(t/T_2^*)^2}$.
The corresponding rates and field variance are specified by
\begin{equation}
\begin{aligned}
&\Gamma_-=[T_1(1+r_s)]^{-1},\qquad \Gamma_+=r_s\Gamma_-,\\
&r_s=e^{-E_Z/(k_BT_b)},\qquad \sigma_Z=\sqrt2\hbar/T_2^*.
\end{aligned}
\label{eq:sm-spin-rates}
\end{equation}

\subsection{Spin-transfer fidelity and phase correction}
\label{subsec:sm-fidelity-phase}
Successful transfer requires the electron to reach the target
orbital--valley state and preserve its input spin. We therefore
initialize each Pauli spin state $\ket{\psi_r}$ in
$\ket{g_e(0),\psi_r}$, where $\ket{g_e(s)}$ is the ground state
of $H_e(s)$, and project onto $\ket{g_e(1)}$ at the destination.
Averaging over the six inputs and noise realizations, with a common
$z$ rotation to compensate the accumulated spin phase, gives
\begin{equation}
\begin{aligned}
&\overline F(\phi)=\frac16\sum_{r,\xi}p_\xi
\Tr[\Pi_{r\phi}\rho_{r\xi}(T)],\\
&\Pi_{r\phi}=\dyad{g_e(1)}\otimes
R_z(\phi)\dyad{\psi_r}R_z^\dagger(\phi),\\
&J=1-\max_\phi\overline F(\phi).
\end{aligned}
\label{eq:sm-six-state}
\end{equation}
To separate leakage from the remaining spin error, define
$\mathcal P_{\rm comp}(s)=\ket{g_e(s)}\bra{g_e(s)}\otimes I_\sigma$
and $P_{\rm comp}=\operatorname{Tr}(\mathcal P_{\rm comp}\rho)$.
Writing the projected spin block for one input as
$r=P_{\rm comp}\rho_\sigma^{\rm cond}$ gives
\begin{equation}
1-F=P_{\rm leak}+P_{\rm comp}(1-F_\sigma^{\rm cond}),
 \qquad P_{\rm leak}=1-P_{\rm comp}.
 \label{eq:sm-leakage-decomposition}
\end{equation}
The population traces in the Letter show one $+x$ input and one
noise realization; the reported fidelities use the full input and
noise average in Eq.~\eqref{eq:sm-six-state}.
The six input Bloch vectors satisfy $\sum_r n_{ri}=0$ and
$\sum_r n_{ri}n_{rj}/6=\delta_{ij}/3$. Their average therefore gives
the uniform pure-spin average for the linear, potentially
trace-decreasing channel obtained by projection onto the target.
Linearity also allows us to compute this average from four operator
responses. We evolve
$R_\mu(0)=\ket{g_e(0)}\bra{g_e(0)}\otimes\sigma_\mu/2$,
$\mu=0,x,y,z$, under the same master equation and define
$r_\mu=\bra{g_e(1)}R_\mu(T)\ket{g_e(1)}$.
The two outputs for spin axis $i$ are $R_0\pm R_i$.
Substituting them into the fidelity gives
\begin{equation}
\begin{aligned}
&F_6(\phi)=A+B\cos\phi+C\sin\phi,\\
&A=\tfrac12\Tr r_0+\tfrac16\Tr(\sigma_zr_z),\\
&B=\tfrac16\Tr(\sigma_xr_x+\sigma_yr_y),\\
&C=\tfrac16\Tr(\sigma_yr_x-\sigma_xr_y),\\
&\phi_*=\operatorname{atan2}(\overline C,\overline B),\qquad
\overline F_*=\overline A+\sqrt{\overline B^{\,2}+\overline C^{\,2}}.
\end{aligned}
\label{eq:sm-common-phase}
\end{equation}
Averaging before phase maximization gives a common correction for
all inputs and noise paths. At $\overline B=\overline C=0$, the phase
is undetermined and the optimized objective can be nondifferentiable.
For $\overline B^2+\overline C^2>0$, stationarity gives
$dJ=-d\overline A-\cos\phi_*d\overline B-\sin\phi_*d\overline C$.
Variation of the terminal responses then gives
\begin{equation}
\begin{aligned}
&\Lambda_0(T)=-\dyad{g_e(1)}\otimes I/2,\\
&\Lambda_i(T)=-\dyad{g_e(1)}\otimes
R_z(\phi_*)\sigma_iR_z^\dagger(\phi_*)/6.
\end{aligned}
\label{eq:sm-response-terminal}
\end{equation}

\subsection{Control parameterization and adjoint gradients}
\label{subsec:sm-adjoint-gradients}
We control the passage speed through segment durations $d_j>0$.
On $[s_j,s_{j+1}]$, define $\Delta s_j=s_{j+1}-s_j$, midpoint
$\bar s_j$, and start time $t_j=\sum_{k<j}d_k$.
Then $s(t)=s_j+(t-t_j)\Delta s_j/d_j$ determines the physical pulses.
Setting $a_j=f_{\min}T\Delta s_j$ and $b_j=d_j^{\rm LA}-a_j>0$
in the weights below recovers numerical LA at $\theta=0$ and
enforces $\sum_jd_j=T$, $d_j\geq a_j$, and
$\dot s\leq(f_{\min}T)^{-1}$. The parameterization and its Jacobian are
\begin{align}
&q_j=\sum_{m=1}^M\theta_m\cos(m\pi\bar s_j),\qquad
P_j=\frac{b_je^{q_j}}{\sum_kb_ke^{q_k}}, \notag\\*
&d_j=a_j+\qty(T-\sum_ka_k)P_j,\qquad \abs{\theta_m}\leq\theta_{\max}.
\label{eq:sm-control-parameterization}\\[2pt]
&D_{jm}=\pdv{d_j}{\theta_m}=(d_j-a_j)\qty[\cos(m\pi\bar s_j)-\sum_kP_k\cos(m\pi\bar s_k)],\qquad
\sum_jD_{jm}=0.
\label{eq:sm-control-jacobian}
\end{align}

To derive the gradient, we express the evolution in the path
coordinate, with $w=dt/ds$, and introduce the real inner product
$\langle A,B\rangle=\Re\operatorname{Tr}(A^\dagger B)$.
Varying the augmented functional
$J_T+\mathbb E\int_0^1\langle\Lambda,\mathcal L_s\rho-\rho'\rangle ds$
and integrating by parts gives the adjoint equation and
gradient~\cite{Boscain2021,Khaneja2005,Koch2022,Gautier2025}, with
terminal values from Eq.~\eqref{eq:sm-response-terminal}:
\begin{align}
&\partial_s\rho=\mathcal L_s\rho=-\frac{i}{\hbar}\comm{w(H_0+H_n)+G}{\rho}
+w\sum_k\mathcal D[C_k]\rho.
\label{eq:sm-path-master}\\[2pt]
&\Lambda'=-\mathcal L_s^\dagger\Lambda, \notag\\*
&\delta J=\mathbb E\int_0^1\langle\Lambda,(\delta\mathcal L_s)\rho\rangle\,\dd s.
\label{eq:sm-continuous-adjoint}
\end{align}

Temporal noise introduces an additional dependence through
$t(s)=\int_0^sw(u)du$: changing the rate shifts all subsequent
sampling times. Introducing a clock costate $p_t$ accounts for this
response. With the sum over the four operator responses understood,
and each partial derivative taken at fixed value of the other
variable, we obtain
\begin{align}
&p_t'=-\mathbb E\langle\Lambda,(\partial_t\mathcal L_s)\rho\rangle,
\qquad p_t(1)=0, \notag\\*
&\fdv{J}{w(s)}=
\mathbb E\langle\Lambda,(\partial_w\mathcal L_s)\rho\rangle+p_t(s),
\label{eq:sm-clock-adjoint}\\[2pt]
&(\partial_w\mathcal L_s)\rho=-\frac{i}{\hbar}\comm{H_0+H_n(t)}{\rho}
+\sum_k\mathcal D[C_k]\rho, \notag\\*
&(\partial_t\mathcal L_s)\rho=-\frac{iw}{\hbar}\comm{\dot H_n(t)}{\rho}.
\end{align}

To evaluate the gradient consistently with the simulated dynamics,
we differentiate the same propagation map used for the fidelity.
At the Gauss points
$c_{1,2}=1/2\mp\sqrt3/6$, define the coherent actions
$A_{j\ell}=d_j[H_0(s_j+c_\ell\Delta s_j)+H_n(t_j+c_\ell d_j)]
+\Delta s_jG(s_j+c_\ell\Delta s_j)$.
We use a fourth-order commutator-free coherent
propagator~\cite{Alvermann2011} between two dissipative half steps.
The resulting segment map is
\begin{equation}
\begin{aligned}
&U_j=e^{X_{j2}}e^{X_{j1}},\\
&X_{j1}=-i(aA_{j1}+bA_{j2})/\hbar,\qquad
X_{j2}=-i(bA_{j1}+aA_{j2})/\hbar,\qquad a,b=(3\pm2\sqrt3)/12,\\
&\mathcal E_j=\mathcal B_j\circ\mathcal U_j\circ\mathcal B_j,\\
&\mathcal B_j=e^{d_j\mathcal D_j/2},\qquad
\mathcal U_j(\rho)=U_j\rho U_j^\dagger,\qquad
\mathcal D_j=\sum_k\mathcal D[C_k(\bar s_j)].
\end{aligned}
\label{eq:sm-strang}
\end{equation}
The symmetric composition of coherent evolution $\mathcal U_j$
and dissipative half steps $\mathcal B_j$ has second-order accuracy.
Bath maps on independent tensor factors commute and are applied
separately. Differentiating the coherent actions with respect to
the segment duration and start time gives
\begin{equation}
\begin{aligned}
&\partial_{d_j}A_{j\ell}=H_0(s_{j\ell})+H_n(t_{j\ell})
+d_jc_\ell\dot H_n(t_{j\ell}),\\
&\partial_{t_j}A_{j\ell}=d_j\dot H_n(t_{j\ell}).
\end{aligned}
\label{eq:sm-action-derivative}
\end{equation}
We differentiate the matrix exponentials using the Fr\'echet derivative,
$\mathfrak L_{\exp}(X;Y)=\int_0^1e^{(1-u)X}Ye^{uX}du$,
and use the product rule to obtain $\partial_\zeta U_j$.
In the eigenbasis of $X$, the derivative multiplies each matrix
element by $(e^{x_a}-e^{x_b})/(x_a-x_b)$, with the limit $e^{x_a}$
for coincident eigenvalues. Including the derivatives of both bath
half steps gives
\begin{equation}
\begin{aligned}
&\partial_{d_j}\mathcal E_j=
\tfrac12\mathcal D_j\mathcal B_j\mathcal U_j\mathcal B_j
+\mathcal B_j(\partial_{d_j}\mathcal U_j)\mathcal B_j
+\tfrac12\mathcal B_j\mathcal U_j\mathcal D_j\mathcal B_j,\\
&\partial_{t_j}\mathcal E_j=\mathcal B_j(\partial_{t_j}\mathcal U_j)\mathcal B_j,\\
&(\partial_\zeta\mathcal U_j)(\rho)=
(\partial_\zeta U_j)\rho U_j^\dagger+U_j\rho(\partial_\zeta U_j)^\dagger.
\end{aligned}
\label{eq:sm-complete-step-derivative}
\end{equation}
We propagate the adjoint backward as
$\Lambda_j=\mathcal E_j^\dagger\Lambda_{j+1}$ and accumulate
$A_j=\mathbb E\langle\Lambda_{j+1},(\partial_{d_j}\mathcal E_j)\rho_j\rangle$
and
$B_j=\mathbb E\langle\Lambda_{j+1},(\partial_{t_j}\mathcal E_j)\rho_j\rangle$.
Since $\partial t_k/\partial d_j=1$ for $k>j$, changing one segment
also contributes through every later clock shift. Quasistatic fields
give $B_j=0$, while finite-frequency fields enter through $\dot H_n$.
Combining these contributions with the duration Jacobian gives
\begin{equation}
\begin{aligned}
&\Phi_j=\pdv{J}{d_j}=A_j+\sum_{k>j}B_k,\\
&\pdv{J}{\theta_m}=
\sum_j(d_j-a_j)\qty(\Phi_j-\sum_kP_k\Phi_k)\cos(m\pi\bar s_j).
\end{aligned}
\label{eq:sm-parameter-gradient}
\end{equation}

\subsection{Optimization, gradient validation, and control sensitivity}
\label{subsec:sm-optimization-checks}
Starting from numerical LA, we update the controls with a
bound-constrained dogleg trust-region method with a damped
Broyden--Fletcher--Goldfarb--Shanno (BFGS) approximation to the
curvature. The agreement between the actual and predicted decrease
in $J$ sets the trust-region radius. Table~\ref{tab:parameters-settings}(b)
lists the control bounds and iteration budget.
\begin{figure}[!tbp]
 \centering
 \includegraphics[width=0.85\linewidth]{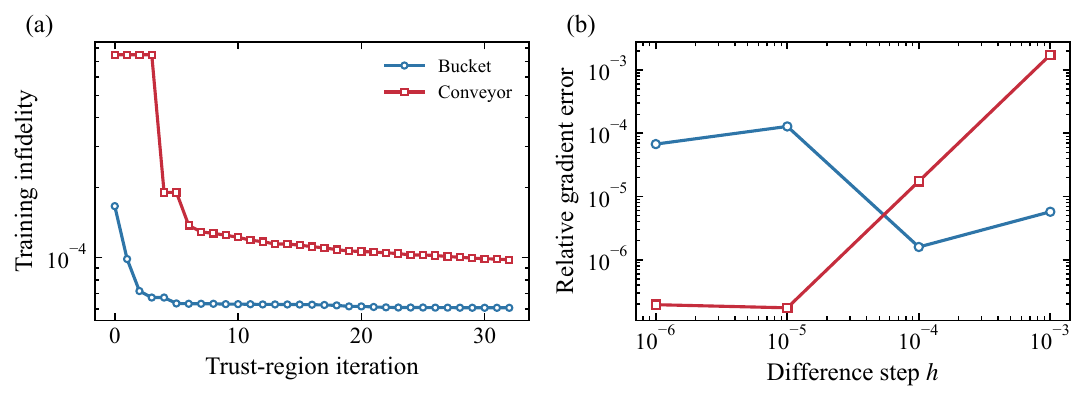}
 \caption{Optimization and derivative checks for the nominal devices.
 (a) Mean infidelity over the optimization ensemble along the iterations,
 starting from numerical LA. Rejected updates retain the current
 objective value. (b) Relative errors of directional gradients
 against central finite differences of the same discrete objective,
 with a fixed noise realization and phase maximization at each
 displaced control. Both evaluations use the same propagation mesh.}
 \label{fig:sm-optimization}
\end{figure}
Figure~\ref{fig:sm-optimization}(a) shows that refinement of the
numerical LA reference reduces the mean infidelity from
$1.67\times10^{-4}$ to $6.07\times10^{-5}$ for the bucket and from
$7.49\times10^{-4}$ to $9.78\times10^{-5}$ for the conveyor over
the optimization ensemble. The final projected-gradient residuals,
$1.10\times10^{-5}$ and $4.80\times10^{-3}$, quantify the remaining
sensitivity within the chosen control family after the stated
iteration budget. Panel (b) checks the gradient against central
finite differences of the same objective. At a perturbed LA control,
we compare directional derivatives using
\begin{equation}
\begin{aligned}
&e_h=\frac{\abs{[J(\theta+h\bm d)-J(\theta-h\bm d)]/(2h)
-\nabla J\cdot\bm d}}{\abs{\nabla J\cdot\bm d}},\\
&\theta_m=\theta_{\rm test}\cos m,\qquad
d_m=\frac{\sin m}{(\sum_n\sin^2n)^{1/2}}.
\end{aligned}
\label{eq:sm-gradient-check}
\end{equation}
Here, $\theta_{\rm test}=0.025$ sets the displacement from numerical
LA, and $\bm d$ is a unit direction. We fix the noise realization
and optimize the common phase at each displaced control.
The relative discrepancy reaches $1.6\times10^{-6}$ for the bucket
and $1.8\times10^{-7}$ for the conveyor. In the latter case, the clock
term contributes about $0.5\%$ of the derivative, well above the
gradient-check error, resolving the effect of shifted noise-sampling
times.

Finally, we use the duration Jacobian at the optimized control to
compare sensitivity to nearby controls. The metric $M$ below
satisfies $\delta\theta^TM\delta\theta=
\sum_j(d_j/T)(\delta d_j/d_j)^2$ to first order, so orthonormal
directions in this metric correspond to comparable relative timing
changes. The landscape sections in the Letter sample this local
control plane at fixed total duration and optimization noise
ensemble, with the common phase recalibrated at each point:
\begin{equation}
\begin{aligned}
&M_{mn}=\sum_j\frac{D_{jm}D_{jn}}{Td_j},\\
&\theta=\theta_{\rm PMP}+\alpha\bm d_1+\beta\bm d_2,
\qquad\bm d_i^TM\bm d_j=\delta_{ij}.
\end{aligned}
\label{eq:sm-landscape-metric}
\end{equation}

\FloatBarrier
\section{Local adiabatic control as an optimization reference}
\label{sec:la}
We derive the LA waveform by minimizing the leading excited-state
admixture and examine how the accumulated phase determines the
terminal excitation. The same construction then gives control
references along the complete device path.

\subsection{Analytic LA control and coherent dynamics}
\label{subsec:sm-analytic-la}
For $H_0(s)+\dot sG(s)$, consider a nondegenerate eigenstate
$H_0\ket g=E_g\ket g$. After removing the dynamical and diagonal
geometric phases, we write the state locally as $\ket g+\ket{\delta g}$,
with $\braket g{\delta g}=0$. Projecting the Schr\"odinger equation
onto $\ket n$, $n\ne g$, and differentiating the instantaneous
eigenvalue equation gives, to first adiabatic order,
\begin{align}
&(E_n-E_g)\braket{n}{\delta g}=\dot s\qty(i\hbar\braket{n}{\partial_sg}-G_{ng}), \notag\\*
&\mel{n}{\partial_sH_0}{g}=(E_g-E_n)\braket{n}{\partial_sg}.
\end{align}
Combining the eigenstate derivative with the moving-basis coupling
$G_{ng}$ gives the covariant derivative $D_sH_0$. Summing the squared
excitation amplitudes then defines the local susceptibility:
\begin{align}
&D_sH_0=\partial_sH_0+\frac{i}{\hbar}\comm{G}{H_0}, \notag\\*
&\braket{n}{\delta g}=-\frac{i\hbar\dot s\mel{n}{D_sH_0}{g}}{(E_n-E_g)^2}, \notag\\*
&K(s)=\hbar^2\sum_{n\ne g}\frac{\abs{\mel{n}{D_sH_0}{g}}^2}{(E_n-E_g)^4}.
\label{eq:sm-general-kernel}
\end{align}
The quantity $\dot s^2K$ measures the leading local adiabatic
dressing and is enhanced by small gaps and rapid eigenstate
rotation along the path. The excitation probability for a
specified initial state also depends on the accumulated phase,
as shown by the exact LZ propagation below. The connection
$G$ makes this response invariant under a change of orbital basis:
$H_0'=U^\dagger H_0U$ and $G'=U^\dagger GU-i\hbar U^\dagger\partial_sU$
give $D_s'H_0'=U^\dagger(D_sH_0)U$.
For a doublet $H_2=cI+\bm h\cdot\bm\eta/2$ in a fixed basis,
the relevant matrix element satisfies
$|\bra+\partial_qH_2\ket-|^2=
[|\partial_q\bm h|^2-(\hat{\bm h}\cdot\partial_q\bm h)^2]/4$.
Using this relation, we obtain the two-level kernel and its local
LZ form,
\begin{equation}
\begin{aligned}
&K_q=\frac{\hbar^2\abs{\bm h\times\partial_q\bm h}^2}{4\abs{\bm h}^6},\\
&K_q^{\rm LZ}=\frac{\hbar^2g^2\kappa^2}{4[g^2+\kappa^2(q-q_*)^2]^3}.
\end{aligned}
\label{eq:sm-lz-kernel}
\end{equation}
The LZ kernel peaks where the gap is smallest and the eigenstates
rotate most rapidly. Its value at the crossing gives the condition
$\hbar\kappa|\dot q|\ll g^2$ for adiabatic following.

To suppress this local excitation, we minimize
$J_a=\int_0^\tau K_q(q)u^2dt$ at fixed endpoints and duration $\tau$,
using $u=\dot q>0$ as the control. PMP gives the control Hamiltonian
and stationarity condition in the minimum
convention~\cite{Boscain2021}. Differentiating the stationarity
condition and substituting the costate equation gives a first
integral, with $\gamma$ fixed by the endpoint and duration constraints:
\begin{align}
&\mathcal H_a=K_q(q)u^2+pu,\qquad \dot p=-K_q'(q)u^2, \notag\\*
&2K_qu+p=0,\qquad 2K_q\dot u+K_q'u^2=0.
\label{eq:sm-la-time-pmp}\\[2pt]
&u\sqrt{K_q}=\gamma,\qquad \gamma=\frac1\tau\int_{q_i}^{q_f}\sqrt{K_q(q)}\,\dd q, \notag\\*
&J_{a,\min}=\tau\gamma^2.
\label{eq:sm-la-variational}
\end{align}
This solution saturates the Cauchy--Schwarz bound
$\tau J_a\geq[\int\sqrt{K_q}\,dq]^2$ and therefore minimizes the
cost within the monotonic class. The passage keeps the leading
admixture constant by slowing near the anticrossing and accelerating
as the gap opens, as in LA and fast quasiadiabatic
control~\cite{Roland2002,MartinezGaraot2015,Buonacorsi2020}.
For constant LZ parameters $g,\kappa>0$, define
$\chi(q)=\kappa(q-q_*)/[g^2+\kappa^2(q-q_*)^2]^{1/2}$.
Since $\sqrt{K_q}\,dq=\hbar\,d\chi/(2g)$, the LA condition makes
$\chi$ linear in time. Inverting this relation gives the waveforms
below for arbitrary endpoints and for $q_*\pm d$, where
$z=2t/\tau-1$:
\begin{align}
&\chi(t)=\chi_i+(\chi_f-\chi_i)t/\tau, \notag\\*
&q_{\rm LA}(t)=q_*+\frac g\kappa\frac{\chi(t)}{\sqrt{1-\chi(t)^2}}, \notag\\*
&\dot q_{\rm LA}(t)=\frac{g(\chi_f-\chi_i)}{\kappa\tau[1-\chi(t)^2]^{3/2}},
\qquad\gamma=\frac{\hbar(\chi_f-\chi_i)}{2g\tau}.
\label{eq:sm-la-asymmetric}\\[2pt]
&q_{\rm LA}(t)=q_*+\frac{gdz}{\sqrt{g^2+\kappa^2d^2(1-z^2)}}, \notag\\*
&\dot q_{\rm LA}(t)=\frac{2gd(g^2+\kappa^2d^2)}{\tau[g^2+\kappa^2d^2(1-z^2)]^{3/2}}.
\label{eq:sm-la-explicit}
\end{align}

The speed is smallest at $t=\tau/2$, over a characteristic width
$g/\kappa$. Choosing $q=\epsilon$ gives the bucket waveform and
$t_c(t)=t_m\cos^2[\pi\epsilon(t)/(2\epsilon_m)]$; choosing $q=X$
gives the conveyor position and velocity.

To determine the terminal excitation, we solve the dynamics under
this waveform. Define $\Omega=\sqrt{g^2+\kappa^2(q-q_*)^2}$ and
the mixing angle by $\cos\vartheta=\kappa(q-q_*)/\Omega$ and
$\sin\vartheta=g/\Omega$. Along an LA passage,
$\dot\vartheta/\Omega$ is constant, so evolution in the instantaneous
eigenbasis is a fixed-axis rotation after removing the scalar phase.
Starting in the lower eigenstate, we obtain
\begin{align}
&H_{\rm ad}=cI+\frac\Omega2\eta_z-\frac{\hbar\dot\vartheta}{2}\eta_y,
\qquad \frac{\dot\vartheta}{\Omega}=-\frac{2\gamma}{\hbar}, \notag\\*
&U_{\rm ad}(t)=\exp\qty[-\frac{i\Phi(t)}2(\eta_z+2\gamma\eta_y)],
\qquad\Phi(t)=\frac1\hbar\int_0^t\Omega(t')\,\dd t'.
\label{eq:sm-la-exact-propagator}\\[2pt]
&P_+(\tau)=\frac{4\gamma^2}{1+4\gamma^2}
\sin^2\qty[\frac{\sqrt{1+4\gamma^2}}2\Phi(\tau)], \notag\\*
&\Phi(\tau)=\frac{g\tau}{\hbar}\frac{\arcsin\chi_f-\arcsin\chi_i}{\chi_f-\chi_i}.
\label{eq:sm-la-exact-excitation}
\end{align}
The terminal excitation oscillates with the accumulated phase,
with an envelope approaching $4\gamma^2$ in the slow limit.
Thus, even at constant local admixture, small changes in the passage
can alter the coherent recombination of excitation
amplitudes~\cite{MartinezGaraot2015}, motivating optimization
of the final fidelity.
\begin{figure}[!tbp]
 \centering
 \includegraphics[width=0.88\linewidth]{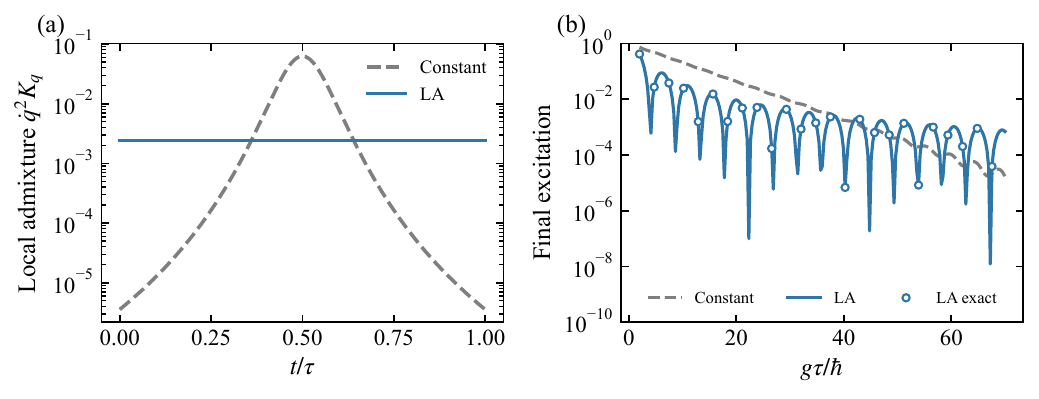}
 \caption{Local adiabaticity and terminal excitation in an isolated
 LZ passage. (a) Leading local admixture for constant-rate and
 analytic LA controls at $g\tau/\hbar=20$.
 (b) Final excited-state probability from direct propagation as
 a function of duration. Open circles show the exact LA result,
 Eq.~\eqref{eq:sm-la-exact-excitation}.
 Both controls connect $\kappa(q-q_*)/g=-5$ and $+5$ and start
 in the lower instantaneous eigenstate. The LA waveform keeps
 the local admixture constant, while the accumulated phase
 produces oscillations in the terminal excitation.}
 \label{fig:sm-la-validation}
\end{figure}
Figure~\ref{fig:sm-la-validation} compares this prediction with direct
Schr\"odinger evolution. The absolute discrepancy stays below
$10^{-11}$ across the displayed duration range, confirming both the
excitation scale and its phase-dependent oscillations.

\subsection{Full-path LA references and numerical comparison}
\label{subsec:sm-full-path-la}
To extend the local construction along the full path, we reduce
$H_0+G/T$ for each spin branch. The bucket has one crossing and
the conveyor has six, with adjacent conveyor regions joined at
electronic-gap maxima. Averaging the two branch costs gives
$K_{\rm eff}$ in region $j$. For boundaries
$b_0=0<\cdots<b_N=1$, its integral determines the regional weights
$\mathcal A_j$, durations $\tau_j$, and continuous time coordinate:
\begin{align}
&K_{\rm eff}(s)=\frac12\sum_{\sigma=\pm1}
\frac{\hbar^2g_{j\sigma}^2k_{j\sigma}^2}{4[g_{j\sigma}^2+k_{j\sigma}^2(s-s_{j\sigma})^2]^3}, \notag\\*
&k_{j\sigma}=\abs{\partial_s\bm h_\sigma(s_{j\sigma})}.
\label{eq:sm-piecewise-kernel}\\[2pt]
&\mathcal A_j=\int_{b_{j-1}}^{b_j}\sqrt{K_{\rm eff}(s)}\,\dd s,
\qquad \tau_j=T\frac{\mathcal A_j}{\sum_k\mathcal A_k}, \notag\\*
&t(s)=\sum_{k<j}\tau_k+\frac{T}{\sum_k\mathcal A_k}
\int_{b_{j-1}}^s\sqrt{K_{\rm eff}(u)}\,\dd u.
\label{eq:sm-joined-la}
\end{align}
Equation~\eqref{eq:sm-la-asymmetric} gives the inverse for a single
branch; numerical integration of the spin-averaged kernel gives
$\mathrm{LA}_{\rm eff}$. Applying the same construction to the
four-level electronic Hamiltonian gives $\mathrm{LA}_{\rm num}$.
For the separable conveyor model, only $\ket{1,g_v}$ and
$\ket{0,e_v}$ contribute, with gaps $E_o,E_v$ and squared matrix
elements $E_o^2p_o^2X'^2/\hbar^2,E_v^2\varphi'^2/4$, respectively.
Substitution into the electronic kernel gives
\begin{align}
&H_e=\tfrac12\Tr_\sigma H_0,\qquad G_e=\tfrac12\Tr_\sigma G, \notag\\*
&D_sH_e=\partial_sH_e+\frac{i}{\hbar}\comm{G_e}{H_e}, \notag\\*
&K_{\rm num}=\hbar^2\sum_{n\ne g_e}
\frac{\abs{\mel{n_e}{D_sH_e}{g_e}}^2}{(E_n^e-E_{g_e}^e)^4}.
\label{eq:sm-electronic-kernel}\\[2pt]
&K_{{\rm num},c}(s)=\frac{p_o^2X'(s)^2}{E_o^2}
+\frac{\hbar^2\varphi'(s)^2}{4E_v(s)^2} \notag\\*
&\qquad \qquad=\frac{m_tX'(s)^2}{2E_o}+\frac{\hbar^2\varphi'(s)^2}{4E_v(s)^2}.
\label{eq:sm-conveyor-kernel}
\end{align}
The two terms describe orbital motion and spatial rotation of the
valley eigenstates, respectively. The electronic kernel therefore
includes both the orbital contribution and the valley response
between the locally linearized crossings.
\begin{figure}[!tbp]
 \centering
 \includegraphics[width=\linewidth]{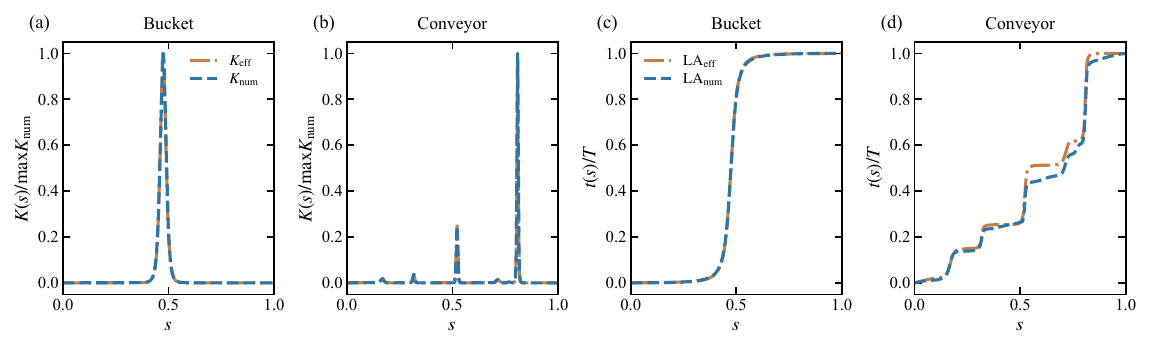}
 \caption{Susceptibility and accumulated LA time before endpoint
 regularization. (a),(b) Spin-averaged local effective-model kernel
 and full-path electronic kernel, with a common normalization within
 each device. (c),(d) Their normalized integrals of $\sqrt K$,
 giving $t(s)/T$ for the ideal fixed-duration construction.
 Panels (a),(c) show the bucket and panels (b),(d) the conveyor.
 The local model uses the parameters and crossing regions retained
 in the calculation of the main-text $\mathrm{LA}_{\rm eff}$ controls.}
 \label{fig:sm-kernels}
\end{figure}
Figure~\ref{fig:sm-kernels} compares the kernels and the resulting
cumulative times. Their maximum difference is about $0.7\%$ of $T$
for the bucket and $7.1\%$ for the conveyor. A single charge
anticrossing captures most of the bucket response, whereas the
conveyor references assign different weights to successive slow
passages and the intervening regions.

To obtain smooth endpoints, we introduce
$s=f(u)=10u^3-15u^4+6u^5$, $0\leq u\leq1$, and add a positive
baseline fraction $0<b<1$ to the time density. With
$\mathcal A=\int_0^1\sqrt{K(s)}ds$ and $f'(u)=30u^2(1-u)^2$,
the path speed then vanishes continuously at both endpoints.
For the conveyor, Gaussian smoothing with reflecting boundaries
gives the cosine expansion and time integral below:
\begin{align}
&r_0(u)=b+(1-b)\frac{f'(u)\sqrt{K[f(u)]}}{\mathcal A}, \notag\\*
&\dv{t}{u}=Tr_0(u),\qquad \int_0^1r_0\dd u=1.
\label{eq:sm-la-regularization}\\[2pt]
&c_n=2\int_0^1r_0(u)\cos(n\pi u)\dd u, \notag\\*
&r(u)=1+\sum_{n\geq1}c_ne^{-(n\pi\sigma_u)^2/2}\cos(n\pi u), \notag\\*
&C(u)=\frac{t(u)}T=u+\sum_{n\geq1}\frac{c_n}{n\pi}
e^{-(n\pi\sigma_u)^2/2}\sin(n\pi u).
\label{eq:sm-smooth-la}
\end{align}
For the bucket, $r=r_0$ and $C(u)=\int_0^ur_0(v)dv$.
The physical waveform follows from $s(t)=f[C^{-1}(t/T)]$ and
$\dot s=f'(u)/(Tr(u))$. Uniform sampling of
$m(s)=\beta s+(1-\beta)C[f^{-1}(s)]$ gives path edges and durations
\begin{equation}
d_j^{\rm LA}=T\bqty{C[f^{-1}(s_{j+1})]-C[f^{-1}(s_j)]}.
\label{eq:sm-la-mesh}
\end{equation}
The mixed mesh resolves both slow passages and intervening regions.
We integrate the electronic kernel adaptively and the effective
kernels within their crossing regions, using the parameters in
Table~\ref{tab:parameters-settings}(b). The resulting numerical LA
waveform initializes PMP (Sec.~\ref{sec:control}).

Evaluating both references with the eight-level dynamics gives
similar bucket infidelities, $1.73\times10^{-4}$ and
$1.67\times10^{-4}$ for effective and numerical LA. For the conveyor,
the full-path electronic response reduces the mean from
$5.86\times10^{-3}$ to $7.49\times10^{-4}$ over the optimization
ensemble. The larger conveyor improvement is consistent with its
more varied spectral response along the path. Further improvement
through terminal-fidelity optimization is shown in
Fig.~\ref{fig:sm-optimization}.

\begin{table}[!tp]
\centering
\caption{Noise and reservoir parameters used in the simulations.
$A_\epsilon$ is the one-sided spectral amplitude at 1 Hz, and
valley root-mean-square (RMS) amplitudes refer to each real component. The conveyor
$T_2^*$ is an effective parameter for the assumed quasistatic
Zeeman field. The source column identifies measured scales and
model assumptions discussed in the text.}
\label{tab:noise}
\small
\begin{tabular}{lccc}
\toprule Parameter & Bucket & Conveyor & Source/status\\\midrule
$A_\epsilon$ ($\mu$eV/$\sqrt{\mathrm{Hz}}$ at 1 Hz) & 0 & 0.90 & Scale~\cite{DegliEsposti2024Noise}\\
Quasistatic charge RMS ($\mu$eV) & $\sqrt2\times6.5$ & 0 & Converted~\cite{DeSmet2025}\\
$\sigma_{v,t}$ ($\mu$eV) & 0.03 & 0.03 & Assumed\\
$\tau_v$ (ns) & 10 & 10 & Assumed\\
$f_0$ (Hz), $\alpha$ & 1, 1 & 1, 1 & Model~\cite{Connors2022Noise}\\
Charge band (Hz) & $(1,2\times10^6)$ & $(1,2\times10^6)$ & Selected band\\
Valley band (Hz) & $(1,2\times10^8)$ & $(1,2\times10^8)$ & Selected band\\
$T_2^*$ (ns) & 1750 & 2900 & Scale~\cite{DeSmet2025}; assumed\\
$T_1$ (ns) & $10^9$ & $10^9$ & Scale~\cite{Hollmann2020Relaxation}\\
$T_b$ (K) & 0.2 & 0.2 & Scale~\cite{Penthorn2020Valley}\\
$\gamma_o$ (ns$^{-1}$) & 0.01 & 10 & Model; scale~\cite{Langrock2023}\\
$E_{o,\rm ref}$ ($\mu$eV), $n_o$ & 100, 3 & 1600, 3 & Model\\
$\gamma_v$ (ns$^{-1}$) & $7.65\times10^{-8}$ & $7.65\times10^{-8}$ & Reference lifetime\\
$E_{v,\rm ref}$ ($\mu$eV), $n_v$ & 43, 5 & 43, 5 & Scale; model~\cite{Penthorn2020Valley}\\
$T_{v,\rm ref}$ (ns) & $12\times10^6$ & $12\times10^6$ & Scale~\cite{Penthorn2020Valley}\\
\bottomrule
\end{tabular}
\end{table}

\FloatBarrier
\section{Noise robustness and numerical validation}
\label{sec:numerical-validation}\label{sec:validation}
\suppressfloats[t]
We test the optimized controls on independent temporal realizations
of the same noise model, with the waveform, calibrated phase, and
spatial disorder held fixed. We then examine convergence with
respect to static-noise averaging, propagation mesh, and frequency
resolution. The couplings are defined in Sec.~\ref{sec:control};
Table~\ref{tab:noise} gives their parameters and sources.

\subsection{Noise spectra and temporal sampling}
\label{subsec:sm-noise-sampling}
The one-sided power spectral density (PSD) in ordinary frequency
$f$ is a finite-band power law for charge noise and a normalized,
band-limited Ornstein--Uhlenbeck spectrum for each real valley component,
\begin{equation}
\begin{aligned}
&S_\epsilon(f)=A_\epsilon^2(f/f_0)^{-\alpha},\\
&S_v(f)=\frac{4\sigma_{v,t}^2\tau_v}{Z_v[1+(2\pi f\tau_v)^2]},\\
&Z_v=\frac2\pi[\arctan(2\pi f_{v,+}\tau_v)-\arctan(2\pi f_{v,-}\tau_v)].
\end{aligned}
\label{eq:sm-noise-spectra}
\end{equation}
The total charge variance is
$\sigma_{\epsilon,\rm qs}^2+\int_{f_{\epsilon,-}}^{f_{\epsilon,+}}S_\epsilon df$,
including a quasistatic contribution. The normalization $Z_v$ ensures
$\int_{f_{v,-}}^{f_{v,+}}S_vdf=\sigma_{v,t}^2$ for each real valley
component.

The charge-noise amplitude follows measured low-frequency
scales~\cite{DegliEsposti2024Noise}, with a single power law
approximating the frequency-dependent experimental
exponents~\cite{Connors2022Noise}. For the bucket, we use the
convention $\sigma_\epsilon=\sqrt2\gamma_\epsilon$ and the mean
static-dot $T_2^*$ of Ref.~\cite{DeSmet2025}. The conveyor $T_2^*$,
conversion length $\ell_Q$, temporal valley parameters, frequency
bands, and independent charge and valley fields are model assumptions.
Low-field spin lifetimes exceeding one second motivate
$T_1$~\cite{Hollmann2020Relaxation}. The conveyor orbital rate uses
a subnanosecond scale at meV splitting~\cite{Langrock2023}; the bucket
prefactor and cubic energy dependence are model choices. The valley
lifetime, splitting, temperature, and phonon power law follow
Ref.~\cite{Penthorn2020Valley}, with the downward lifetime fixing
$\gamma_v=[1-e^{-E_{v,\rm ref}/(k_BT_b)}]/T_{v,\rm ref}$.

To generate temporal realizations, we divide each frequency band
into logarithmic bins with centers $f_k=\sqrt{f_k^-f_k^+}$ and
powers $V_k=\int_{f_k^-}^{f_k^+}S(f)df$. Independent standard normal
coefficients $a_k,b_k$, held fixed during optimization, give
differentiable trajectories and hence the clock contribution to
the gradient. With reciprocal units for time and frequency,
\begin{align}
&\xi(t)=\xi_{\rm qs}+\sum_k\sqrt{V_k}
\qty[a_k\cos(\omega_kt)+b_k\sin(\omega_kt)], \notag\\*
&\dot\xi(t)=\sum_k\omega_k\sqrt{V_k}
\qty[-a_k\sin(\omega_kt)+b_k\cos(\omega_kt)],\qquad\omega_k=2\pi f_k,
\label{eq:sm-spectral-noise}
\end{align}
Integrating Eq.~\eqref{eq:sm-noise-spectra} over a bin gives a
logarithm for charge noise with $\alpha=1$ and an arctangent
difference for valley noise:
\begin{align}
&V_{\epsilon,k}=A_\epsilon^2f_0^\alpha
\begin{cases}
\ln(f_k^+/f_k^-),&\alpha=1,\\[4pt]
\dfrac{(f_k^+)^{1-\alpha}-(f_k^-)^{1-\alpha}}{1-\alpha},&\alpha\ne1,
\end{cases} \notag\\*
&V_{v,k}=\sigma_{v,t}^2
\frac{\arctan(2\pi f_k^+\tau_v)-\arctan(2\pi f_k^-\tau_v)}
{\arctan(2\pi f_{v,+}\tau_v)-\arctan(2\pi f_{v,-}\tau_v)}.
\end{align}
Integrating the power within each bin preserves the total variance
under refinement. The covariance is
$\sigma_{\rm qs}^2+\sum_kV_k\cos[\omega_k(t-t')]$.

\begin{table}[!tbp]
\centering
\caption{Independent tests over 26 temporal-noise paths.
The standard error (SE) is evaluated across paths after quasistatic averaging,
and the maximum is taken over the same sample. The last column
gives the absolute change in the mean infidelity upon doubling
the propagation mesh at fixed waveform and phase.}
\label{tab:seed-test}
\begin{tabular}{llcccc}
\toprule
Device & Control & Mean infidelity & SE & Sampled maximum & Mesh change\\
\midrule
Bucket & Constant & $9.66\times10^{-3}$ & $1.30\times10^{-6}$ & $9.67\times10^{-3}$ & $6.92\times10^{-11}$\\
Bucket & $\mathrm{LA}_{\rm num}$ & $1.67\times10^{-4}$ & $8.06\times10^{-9}$ & $1.67\times10^{-4}$ & $6.72\times10^{-11}$\\
Bucket & PMP & $6.53\times10^{-5}$ & $8.12\times10^{-9}$ & $6.54\times10^{-5}$ & $4.59\times10^{-11}$\\
Conveyor & Constant & $1.58\times10^{-2}$ & $6.71\times10^{-4}$ & $2.34\times10^{-2}$ & $2.91\times10^{-8}$\\
Conveyor & $\mathrm{LA}_{\rm num}$ & $5.94\times10^{-4}$ & $4.48\times10^{-5}$ & $1.20\times10^{-3}$ & $9.53\times10^{-9}$\\
Conveyor & PMP & $1.17\times10^{-4}$ & $7.98\times10^{-6}$ & $1.98\times10^{-4}$ & $1.36\times10^{-8}$\\
\bottomrule
\end{tabular}
\end{table}

\subsection{Independent-noise tests and numerical convergence}
\label{subsec:sm-independent-tests}
We average quasistatic Gaussian offsets of RMS $\sigma$ with
Gauss--Hermite nodes $x_l$ and weights $h_l$. For $d$ independent
offsets, product weights give the conditional infidelity $I_r$ of
each temporal realization. The mean and standard error across
independent paths are then
\begin{align}
&\mathbb E f(\xi_{\rm qs})\simeq\frac1{\sqrt\pi}
\sum_lh_l f(\sqrt2\sigma x_l), \notag\\*
&w_\ell=\pi^{-d/2}\prod_{a=1}^dh_{l_a},\qquad p_{r\ell}=w_\ell/N_\xi,
\label{eq:sm-noise-quadrature}\\[2pt]
&I_r=1-\sum_\ell w_\ell F_{6,r\ell},\qquad \overline I=\frac1{N_\xi}\sum_rI_r, \notag\\*
&\operatorname{SE}(\overline I)=
\sqrt{\frac{\sum_r(I_r-\overline I)^2}{N_\xi(N_\xi-1)}}.
\label{eq:sm-test-statistics}
\end{align}
\begin{figure}[!t]
 \centering
 \includegraphics[width=\linewidth]{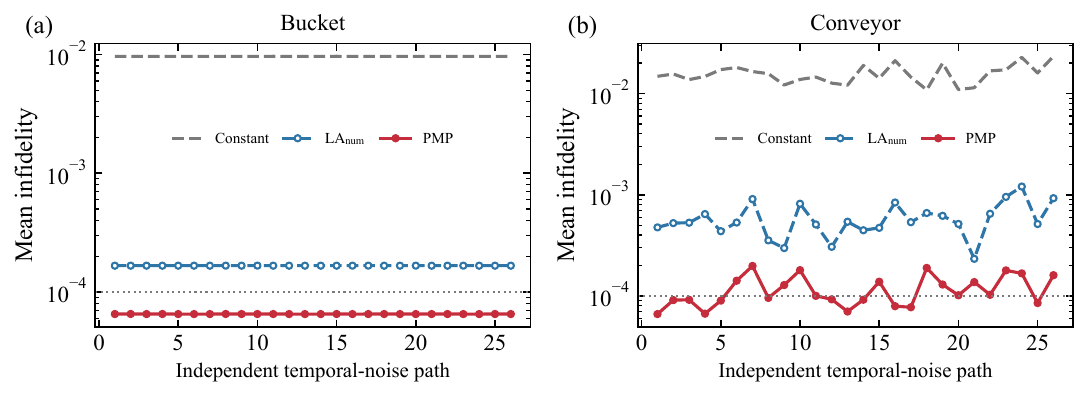}
 \caption{Spin-transfer infidelity under independent temporal noise for
 (a) bucket-brigade and (b) conveyor-mode shuttling. Each index
 denotes one of 26 independent temporal realizations. For each path,
 the fidelity is averaged over six spin inputs and quasistatic
 charge and Zeeman offsets. Constant-rate, numerical LA, and PMP
 controls retain their waveforms and calibrated phases, with
 device and noise parameters fixed throughout the test ensemble.
 Lines guide the eye, and the horizontal dotted line marks $10^{-4}$.}
 \label{fig:sm-seeds}
\end{figure}

The End Matter separately compares controls optimized for individual
noise mechanisms. Each calculation activates the selected
fluctuation or relaxation channel at fixed spatial disorder and
coherent Hamiltonian, then reoptimizes a previously obtained PMP
control at the same gate path and duration. Closed denotes unitary
evolution, and All noise combines all six mechanisms. Averaging over
the six spin inputs and the corresponding optimization ensemble gives
$5.19\times10^{-5}$ and $8.30\times10^{-5}$ for the all-noise bucket
and conveyor controls, respectively.

For the independent tests, we use the main-text dynamical controls
and evaluate all three protocols on the same 26 new temporal paths
[Fig.~\ref{fig:sm-seeds} and Table~\ref{tab:seed-test}]. Relative to
numerical LA, PMP reduces the mean infidelity from
$1.67\times10^{-4}$ to $6.53\times10^{-5}$ for the bucket and from
$5.94\times10^{-4}$ to $1.17\times10^{-4}$ for the conveyor, factors
of approximately $2.6$ and $5.1$. The improvement thus persists
under new realizations of the same environment. The conveyor test
mean lies slightly above $10^{-4}$, compared with
$9.78\times10^{-5}$ over the optimization ensemble.

The different spreads in Fig.~\ref{fig:sm-seeds} follow from the
noise models. For the bucket, the same quasistatic charge and Zeeman
distributions are averaged for every path, leaving the weak temporal
valley field to produce sample variation. For the conveyor, temporal
charge and valley fluctuations produce a broader distribution.
The standard errors therefore quantify temporal variation after
quasistatic averaging.

\begin{table}[!htbp]
\caption{Nominal device parameters and numerical settings for the
main-text dynamical comparisons and independent noise tests.
(a) Device parameters. $E_{o,b}$ sets the Gaussian orbital width,
and the spin-mixing amplitudes use the envelopes in
Eqs.~\eqref{eq:sm-bucket-full} and \eqref{eq:sm-conveyor-full}.
(b) Control and evaluation settings. Static-node counts give
Gaussian quadrature orders, and spectral-path counts give the
number of independent temporal realizations.}
\label{tab:parameters-settings}
\centering
\footnotesize
\setlength{\tabcolsep}{3pt}
\begin{minipage}[t]{0.53\linewidth}
\vspace{0pt}
\centering
\textbf{(a) Device parameters}\par\smallskip
\begin{tabular}{lcc}
\toprule
Parameter & Bucket & Conveyor\\
\midrule
\parbox[t]{0.48\linewidth}{\raggedright $\hbar^2/m_t$ ($\mu$eV nm$^2$)\strut} & \multicolumn{2}{c}{401052}\\
\parbox[t]{0.48\linewidth}{\raggedright Duration $T$ (ns)\strut} & 1.65 & 40\\
\parbox[t]{0.48\linewidth}{\raggedright Distance $d_b$ or $L$ (nm)\strut} & 90 & 280\\
\parbox[t]{0.48\linewidth}{\raggedright Orbital scale $E_o$ ($\mu$eV)\strut} & 1000 & 1600\\
\parbox[t]{0.48\linewidth}{\raggedright Detuning range $[-\epsilon_m,\epsilon_m]$ ($\mu$eV)\strut} & $[-600,600]$ & ---\\
\parbox[t]{0.48\linewidth}{\raggedright Peak tunneling $t_m$ ($\mu$eV)\strut} & 20 & ---\\
\parbox[t]{0.48\linewidth}{\raggedright Valley mean parameter $\mu_v$ ($\mu$eV)\strut} & 228.2604 & 0.1\\
\parbox[t]{0.48\linewidth}{\raggedright Complex fluctuation scale $\sigma_v$ ($\mu$eV)\strut} & 50.9833 & $64.3/\sqrt2$\\
\parbox[t]{0.48\linewidth}{\raggedright Correlation length $\ell_v$ (nm)\strut} & 16 & 16\\
\parbox[t]{0.48\linewidth}{\raggedright Zeeman splitting $E_Z$ ($\mu$eV)\strut} & 48.8 & 48.8\\
\parbox[t]{0.48\linewidth}{\raggedright Zeeman gradient parameter $\delta Z$ ($\mu$eV)\strut} & 0.1344092 & 0.8271335\\
\parbox[t]{0.48\linewidth}{\raggedright Valley-dependent Zeeman coefficient $\delta_{vZ}$ ($\mu$eV)\strut} & 0.00244 & 0.00244\\
\parbox[t]{0.48\linewidth}{\raggedright Spin--orbit amplitude $a_{b,0}$ or $a_{c,0}$ ($\mu$eV)\strut} & 0.0493702 & 0.2456447\\
\parbox[t]{0.48\linewidth}{\raggedright Spin--valley amplitude $\lambda_0$ ($\mu$eV)\strut} & 0.1240700 & 0.1240700\\
\parbox[t]{0.48\linewidth}{\raggedright Charge conversion length $\ell_Q$ (nm)\strut} & --- & 45\\
\parbox[t]{0.48\linewidth}{\raggedright $D_{LL}$ ($\mu$eV)\strut} & $103.0961+27.3666i$ & ---\\
\parbox[t]{0.48\linewidth}{\raggedright $D_{RR}$ ($\mu$eV)\strut} & $128.4400-46.5860i$ & ---\\
\parbox[t]{0.48\linewidth}{\raggedright Rashba coefficient $\alpha_R$ ($\mu$eV nm)\strut} & 5.5 & 5.5\\
\parbox[t]{0.48\linewidth}{\raggedright Relative valley $g$-factor difference $r_{vZ}$\strut} & $2\times10^{-4}$ & $2\times10^{-4}$\\
\parbox[t]{0.48\linewidth}{\raggedright Isolated spin--valley gap $2\lambda_0/h$ (MHz)\strut} & 60 & 60\\
\bottomrule\end{tabular}
\end{minipage}\hfill
\begin{minipage}[t]{0.45\linewidth}
\vspace{0pt}
\centering
\textbf{(b) Control and evaluation settings}\par\smallskip
\begin{tabular}{lcc}
\toprule Setting & Bucket & Conveyor\\\midrule
\parbox[t]{0.56\linewidth}{\raggedright LA/PMP propagation segments\strut} & 1536 & 4096\\
\parbox[t]{0.56\linewidth}{\raggedright Cosine control coefficients\strut} & 16 & 12\\
\parbox[t]{0.56\linewidth}{\raggedright Coefficient bound\strut} & 1.25 & 1.25\\
\parbox[t]{0.56\linewidth}{\raggedright Minimum density $a_j/(T\Delta s_j)$\strut} & 0.15 & 0.15\\
\parbox[t]{0.56\linewidth}{\raggedright LA baseline fraction\strut} & 0.5 & 0.5\\
\parbox[t]{0.56\linewidth}{\raggedright Gaussian width in $u$\strut} & 0 & 0.008\\
\parbox[t]{0.56\linewidth}{\raggedright Mesh mixture $\beta$\strut} & 0.35 & 0.35\\
\parbox[t]{0.56\linewidth}{\raggedright Noise frequency bins $N_f$\strut} & 128 & 128\\
\parbox[t]{0.56\linewidth}{\raggedright Bohr-energy grouping $\varepsilon_B$ ($\mu$eV)\strut} & $10^{-7}$ & $10^{-7}$\\
\parbox[t]{0.56\linewidth}{\raggedright Optimization noise realizations\strut} & 2 & 16\\
\parbox[t]{0.56\linewidth}{\raggedright Optimization static nodes (charge, spin)\strut} & $(3,2)$ & $(1,2)$\\
\parbox[t]{0.56\linewidth}{\raggedright Independent test realizations\strut} & 26 & 26\\
\parbox[t]{0.56\linewidth}{\raggedright Test static nodes (charge, spin)\strut} & $(7,2)$ & $(1,4)$\\
\parbox[t]{0.56\linewidth}{\raggedright Refined static nodes in the fixed-path check\strut} & $(11,4)$ & ---\\
\parbox[t]{0.56\linewidth}{\raggedright Refined test segments\strut} & 3072 & 8192\\
\parbox[t]{0.56\linewidth}{\raggedright Optimization iterations\strut} & 32 & 32\\
\bottomrule\end{tabular}
\end{minipage}
\end{table}

We assess static-noise convergence at fixed temporal realization,
waveform, and phase. Increasing the bucket Gauss--Hermite order
from its optimization to its test value
[Table~\ref{tab:parameters-settings}(b)] raises the PMP infidelity
by about $7.5\%$; further refinement changes it by about $0.06\%$.
The refined static average therefore contributes to the difference
between the optimization and test means.

For propagation convergence, we halve every path and time interval
at fixed physical waveform, noise realization, and phase. The PMP
test mean changes by $4.59\times10^{-11}$ for the bucket and
$1.36\times10^{-8}$ for the conveyor (Table~\ref{tab:seed-test}),
well below the transfer errors and the improvement from optimization.
The calculations use NumPy and SciPy for linear algebra, interpolation,
and exponential derivatives~\cite{Virtanen2020}, and QuTiP for tensor
operators and master-equation solvers~\cite{Johansson2013}.

Frequency discretization controls the temporal correlations of the
sampled noise. To test it, we compare the discrete covariance with
that of the continuous finite-band spectrum:
\begin{equation}
\begin{aligned}
&C_{N_f}(\Delta t)=\sum_kV_k\cos(2\pi f_k\Delta t),\\
&C(\Delta t)=\int_{f_-}^{f_+}S(f)\cos(2\pi f\Delta t)\,\dd f.
\end{aligned}
\label{eq:sm-noise-covariance-check}
\end{equation}

\begin{figure}[!t]
 \centering
 \includegraphics[width=\linewidth]{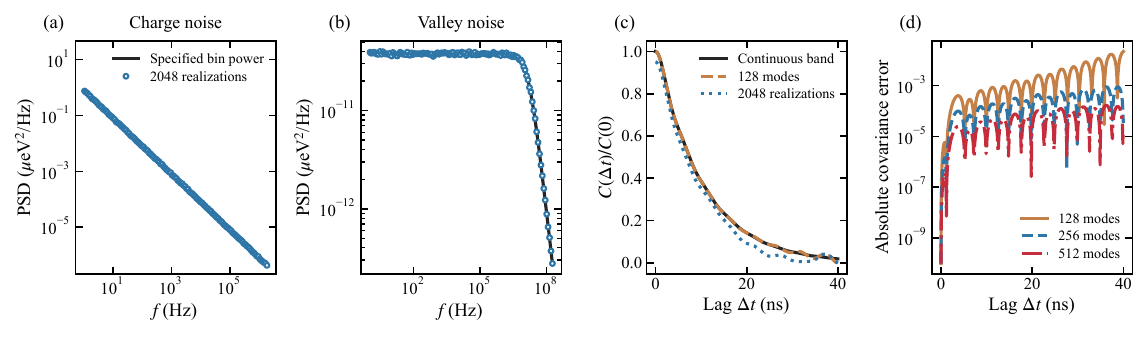}
 \caption{Verification of the temporal-noise generator.
 (a),(b) Specified power per frequency-bin width and empirical
 coefficient variances from 2048 realizations for conveyor charge
 noise and one real component of valley noise. (c) Normalized valley
 covariance from the continuous finite-band spectrum, its 128-mode
 approximation, and the sampled ensemble. (d) Absolute normalized
 covariance error for 128, 256, and 512 frequency bins, evaluated
 against the same continuous finite-band spectrum. The frequency
 band and total variance are fixed as the bin count increases.}
 \label{fig:sm-noise-generator}
\end{figure}

Figure~\ref{fig:sm-noise-generator} shows agreement of sampled and
prescribed spectral powers within $6.3\%$. Over time lags up to the
conveyor duration, frequency refinement reduces the maximum normalized
covariance error from about $2.2\%$ to $0.017\%$, at fixed band and
total variance.

To determine the effect on spin transfer, we refine the frequency
resolution while pairing the realizations. Each Gaussian coefficient
$a$ of variance $v=v_1+v_2$ is split into coefficients of variances
$v_1,v_2$ using an independent standard normal variable $z$:
\begin{equation}
\begin{aligned}
&a_1=(v_1/v)a+\sqrt{v_1v_2/v}\,z,\\
&a_2=a-a_1,\qquad z\sim\mathcal N(0,1).
\end{aligned}
\label{eq:sm-spectral-bridge}
\end{equation}
The new coefficients are independent and sum to the original one.
Applying this construction to both sine and cosine coefficients,
with fixed static offsets, gives four paired realizations at 128,
256, and 512 bins. The bucket infidelity changes by less than
$2\times10^{-9}$ at either refinement. Individual conveyor changes
reach about $10^{-5}$, while their mean decreases from
$7.89\times10^{-5}$ to $7.68\times10^{-5}$, consistent with the
greater conveyor sensitivity to temporal fluctuations. This check
quantifies the effect of the 128-bin representation used for both
optimization and the 26-realization tests.

\bibliographystyle{apsrev4-2}
\bibliography{supplemental/references}